\RequirePackage{fix-cm}
\documentclass[14pt,a4paper,dvipsnames]{extarticle}

\usepackage[left=2cm,top=2cm,right=2cm,bottom=20mm]{geometry}
\usepackage[T1]{fontenc}
\usepackage{amsmath,amsthm,mathtools}
\usepackage[cmintegrals,cmbraces]{newtxmath}
\usepackage[lining]{ebgaramond}
\usepackage{ebgaramond-maths}
\usepackage{euscript}
\makeatletter
\DeclareSymbolFont{ntxletters}{OML}{ntxmi}{m}{it}
\SetSymbolFont{ntxletters}{bold}{OML}{ntxmi}{b}{it}
\re@DeclareMathSymbol{\partial}{\mathord}{ntxletters}{"40}
\re@DeclareMathSymbol{\wp}{\mathord}{ntxletters}{"7D}
\makeatother
\DeclareFontFamily{U}{EBSUB}{}
\DeclareFontShape{U}{EBSUB}{m}{it}{<-> EBGaramond-Italic-tlf-lgr}{}
\DeclareSymbolFont{EBSUB}{U}{EBSUB}{m}{it}
\DeclareMathSymbol{\mu}{\mathord}{EBSUB}{`m}
\usepackage{xcolor}
\usepackage[tracking=true,letterspace=50]{microtype}
\SetTracking{encoding=T1,shape=sc}{50}
\usepackage{enumitem}
\usepackage{etoolbox}
\usepackage{indentfirst}
\usepackage{needspace}
\usepackage{tocloft}
\tocloftpagestyle{empty}

\usepackage[colorlinks=true,linkcolor=MidnightBlue,
            citecolor=MidnightBlue,urlcolor=MidnightBlue]{hyperref}
\newcommand{\ManuscriptAuthors}{Ilia Gaiur and Vladimir Roubtsov}
\hypersetup{
  pdftitle={Elliptic Cartier--Foata--Capelli Integrability and the Fay Identity},
  pdfauthor={\ManuscriptAuthors}
}

\theoremstyle{plain}
\newtheorem{theorem}{Theorem}[section]

\newtheorem{lemma}[theorem]{Lemma}
\newtheorem{proposition}[theorem]{Proposition}
\theoremstyle{definition}
\newtheorem{problem}[theorem]{Problem}

\theoremstyle{remark}
\newtheorem{remark}[theorem]{Remark}

\patchcmd{\thmhead}{(#3)}{#3}{}{}
\makeatletter
\renewenvironment{proof}[1][\proofname]{%
  \par\pushQED{\qed}\normalfont
  \topsep6\p@\@plus6\p@\relax
  \trivlist\item[\hskip\labelsep\bfseries\itshape #1\@addpunct{.}]%
}{\popQED\endtrivlist\@endpefalse}
\makeatother

\newcommand{\C}{\mathbb C}

\newcommand{\Ndet}{\operatorname{Ndet}}
\newcommand{\ECap}{\operatorname{ECapDet}}
\newcommand{\rdet}{\operatorname{rdet}}

\newcommand{\PhiK}{\Phi}

\title{\bf Elliptic Cartier--Foata--Capelli Integrability\\
and the Fay Identity\\[0.35em]}
\author{\ManuscriptAuthors}
\date{}

\begin{document}
\hypersetup{pageanchor=false}
\pagestyle{empty}
\maketitle
\thispagestyle{empty}

\begin{abstract}
We construct a corrected theta-interpolation determinant with
Cartier--Foata row commutation relations. Its scalar denominator contains a
factor \(A(Q)\), where \(Q\) is the sum of the particle coordinates. This
factor obstructs spectral commutativity for generic coupling \(r\). The
correction replaces the weight \(r^m\) of \((\log A)^{(m)}\) by \(r\) for
\(m\geq2\). In rank two the scalar correction is unique up to an additive
constant among functions of \(Q\).

The corrected coefficients are sums over sets of disjoint particle pairs.
In arbitrary rank the commutators with the second-order relative operator
decompose into three-particle expressions multiplied by operators on the
complementary indices. Each three-particle expression vanishes by the
genus-one Fay identity. The relative coefficients give a determinant
realization of the commuting Ochiai--Oshima--Sekiguchi family. At finite
step the correction removes a theta quotient and yields the elliptic
Ruijsenaars difference operators. Their differential limit gives a second
proof of pairwise commutativity. We also obtain local Capelli identities
and a formulation at fixed spectral parameter. For the full double-elliptic
current, the same coordinate-sum correction recovers the left ratios of
Koroteev and Shakirov from the determinant of Grekov and Zotov.

\end{abstract}

\clearpage
{\small\tableofcontents}
\thispagestyle{empty}
\clearpage
\hypersetup{pageanchor=true}
\pagenumbering{arabic}
\pagestyle{plain}

\section{Introduction}\label{sec:introduction}

\subsection{The problem and the main result}

In 1969 Cartier and Foata extended MacMahon's Master Theorem to matrices
whose entries satisfy a simple commutation rule~\cite{CartierFoata1969}.
In the convention we use, entries in different rows commute, while the
order of two entries in the same row can matter.  Each term of the
determinant takes just one entry from each row, so its factors can be
reordered.  Our particle operators satisfy these Cartier--Foata (CF)
relations because each row acts on a single particle coordinate.

B.~Enriquez and V.R. used such determinants to construct commuting
quantum Hamiltonians for Beauville's integrable systems
\cite[Corollary~1.1]{EnriquezRubtsov2003}. Their Poisson analogue is
proved in \cite[Theorem~2.1]{EnriquezRubtsov2003}.
Take a CF matrix with \(n\) rows and columns numbered \(0,\ldots,n\).
Let \(\Delta_j\) be the determinant obtained by omitting column \(j\).
Their theorem states that if the square minors are invertible in the
ambient skew field, the \(n\) ratios \(\Delta_0^{-1}\Delta_j\),
\(1\leq j\leq n\), commute pairwise.

Here we ask whether the normalized elliptic determinants at two values
of the spectral parameter commute.  On the elliptic curve
\(E_\tau=\C/(\mathbb Z+\tau\mathbb Z)\), theta sections take the place
of monomials in the interpolation matrix. Its scalar determinant is
the common denominator. The Frobenius factorization, already present in
the elliptic construction of Odesskii--Rubtsov~\cite{OdesskiiRubtsov2008},
gives
\[
\Delta=A(Q)\prod_{i<j}\theta(q_i-q_j),
\qquad Q=q_1+\cdots+q_n.
\]
Simultaneous translation of the particles preserves every pairwise
difference and changes \(Q\).  The total momentum therefore differentiates
\(A(Q)\).  Already for two particles its logarithmic derivatives produce
a nonzero spectral commutator for generic coupling.

Write \(r\) for the coupling.  For a block of \(m\) differentiated
rows in the product-rule expansion, the coefficient of
\((\log A)^{(m)}\) changes from \(r^m\) to \(r\), for \(m\geq2\).
The definition is given in Section~\ref{sec:q-correction}; it retains
the derivatives required by the powers of
\(\mathcal D_Q=\partial_Q+r(\log A)'\).
The resulting spectral polynomial has commuting coefficients.
In rank two the scalar correction is unique among functions of \(Q\), up
to an additive constant.  In rank three the remaining relative commutator
is proportional to the Frobenius--Stickelberger determinant for three
collinear points on a Weierstrass cubic, which vanishes by the genus-one
Fay identity.

Write the corrected polynomial as
\[
\widetilde D_n(u)=\sum_{k=0}^nR_k(u+\mathcal D_Q)^{n-k},
\]
where the relative operators \(R_k\) act on the particle differences.
We derive their matching coefficients from the separated determinant
and express the correction in the local and fixed-spectral Capelli
identities of Theorems~\ref{thm:matching-capelli}
and~\ref{thm:fixed-spectral}.

V.R. first formulated the viewpoint behind our title in his talk at the
Global Poisson Webinar on 22 April 2021~\cite[slides~30--31]{Roubtsov2021Slides}.
Using the elliptic Beauville--Mukai Hamiltonians as his example, he proposed
viewing the trisecant identity of Fay~\cite{Fay1973} as a universal
paradigm for integrability.
In the quantum system studied here, Theorem~\ref{thm:triple-decomposition}
expresses each commutator \([R_2,R_k]\), for any particle number \(n\),
as a sum over triples of particles.
Each triple contributes a scalar Fay expression multiplied by an operator
on the complementary indices. The genus-one identity makes each such
contribution vanish.

The relative Hamiltonians belong to the elliptic Calogero--Moser family.
In Theorem~\ref{thm:relative-commutativity} we identify each \(R_k\),
after scalar conjugation and normalization, with the corresponding
Ochiai--Oshima--Sekiguchi integral on the relative variables
\cite{OOS1994}.  This proves pairwise commutativity.  Elliptic Dunkl operators
give another construction of quantum integrals \cite{BFV1994,EFMV2011},
as do elliptic Lax matrices \cite{Chalykh2019}.  At finite step the
CF determinant gives Ruijsenaars' operators, whose differential limit
yields a second proof of commutativity in Section~\ref{sec:ore-difference}.
The theta quotient that we remove from
each coefficient has a counterpart in Hasegawa's determinant generating
functions \cite[Theorems~2--3]{Hasegawa1995}.

The same correction has a meaning for the double-elliptic (DELL)
system of Koroteev and Shakirov~\cite{KS}. In the determinant of
Grekov and Zotov~\cite[Theorem~2.3]{GrekovZotov2021}, a particle
can be shifted by any integer multiple of the step. The extra theta
quotient depends only on the sum of these integers. Removing it
mode by mode and dividing on the left by the zero mode gives the
KS Hamiltonians (Proposition~\ref{prop:dell-correction}). At zero
momentum nome this reduces to Theorem~\ref{result:19}.

Koroteev proves formal commutativity in arbitrary rank in
\emph{The Diamond of Integrability}~\cite{Diamond}. A different
proof, with a Lean formalization, is given in~\cite{VRDELL}.
There is also a direct connection with the interpolation problem
at the beginning of this paper. On a regular classical chart
Koroteev recovers the relative DELL Hamiltonians as ratios of
maximal minors by evaluating theta sections on an Abelian surface.
In Section~\ref{sec:elliptic-minors} we compare his rectangular
matrix with the square particle determinant and formulate the
corresponding question about quantum separation of variables.

Zotov~\cite{Z} proves Poisson commutativity and Liouville integrability for
the classical Koroteev--Shakirov Hamiltonians with elliptic momenta and
rational or trigonometric coordinates. His proof uses a Kronecker
interpolation kernel at zeros of the determinant. In our construction the
theta functions live on the coordinate curve. After correction for the
coordinate-sum factor, the Frobenius--Stickelberger identity removes the
three-particle terms in the commutators with the second-order relative
operator.

\subsection{Two determinant constructions involving Fay}

In Sklyanin's approach to separation of variables, one seeks canonical
pairs \((x_i,p_i)\) such that fixing the values of the commuting
Hamiltonians leaves one equation for each pair.  In the spectral-curve
construction, each of these equations says that the point \((x_i,p_i)\)
lies on the curve determined by those values~\cite{Sklyanin1995}.

Gorsky, Nekrasov and Rubtsov (GNR) realized these pairs geometrically
for the Hitchin and Beauville--Mukai systems
\cite[Sections~2.2, 3 and 6]{GorskyNekrasovRubtsov2001}.
Their birational symplectic constructions relate Higgs moduli spaces,
relative Picard spaces of spectral curves, and Hilbert schemes of points.
A relative Picard space has fibre \(\operatorname{Pic}^d(C)\), the space
of isomorphism classes of degree-\(d\) line bundles on a varying smooth
spectral curve \(C\).
The Hilbert scheme \(S^{[h]}\) parametrizes length-\(h\)
zero-dimensional subschemes of a surface \(S\), generically unordered
configurations of \(h\) distinct points.  When \(h\) is the genus of
\(C\), a generic line bundle of degree \(h\) is represented by a unique
effective divisor.  Its points give the separated pairs.  Requiring the
spectral curve to pass through each point gives one row of the linear
system for the coefficients of its equation.

For ordinary Higgs fields the ambient surface is \(T^*\Sigma\), the
cotangent bundle of the base curve.  GNR also treat meromorphic Higgs
fields on the projective line with simple poles and residues in fixed
conjugacy classes.  Such a field is a bundle map
\(V\to V\otimes K_\Sigma(D)\), where \(V\) is a vector bundle on
\(\Sigma\), \(K_\Sigma\) is the cotangent line bundle of \(\Sigma\),
and \(D\) is an effective divisor recording the allowed poles.
Local sections of \(K_\Sigma(D)\) are meromorphic one-forms with poles
bounded by \(D\).
The correspondences preserve the symplectic form on suitable dense open
subsets.  The subsequent Enriquez--Rubtsov theorem gives an algebraic framework
for commuting Hamiltonians in separated variables
\cite{EnriquezRubtsov2003}.

In the elliptic realization of
Odesskii--Rubtsov \cite{OdesskiiRubtsov2008}, the interpolation determinant
was already a product of a theta Vandermonde and a theta factor depending on the coordinate
sum \(Q\).  Their first nontrivial Poisson calculation, in rank three, begins
with a two-point evaluation determinant.  Its elementary algebraic
identity can be written for any two scalar functions \(f,g\), evaluated
at points \(a,b,c,d\):
\[
 \Lambda(a,b)=f(a)g(b)-f(b)g(a)
\]
In the interpolation construction, \(f,g\) are local scalar
representatives of holomorphic sections of a degree-\(n\) line bundle
on \(E_\tau\).  Interpolation means recovering a section from prescribed
values in its fibres; Section~\ref{sec:theta-bundles} specifies the bundle
and evaluation map.  The two-point determinant satisfies the quadratic
Pl\"ucker relation
\[
 \Lambda(a,b)\Lambda(c,d)-\Lambda(a,c)\Lambda(b,d)
 +\Lambda(a,d)\Lambda(b,c)=0.
\]
For an odd theta function, the Frobenius specialization
\[
 \Lambda_\theta(a,b)=\theta(a+b)\theta(a-b)
\]
is alternating in \(a,b\). In either variable it is a section of the same
degree-two theta line bundle. It therefore belongs to the exterior
square of a two-dimensional space of sections and is a scalar multiple
of a two-point evaluation determinant.
The resulting Pl\"ucker relation is the four-theta Riemann relation.
Dividing by the common prime-form factors and introducing the Kronecker
function
\[
 \PhiK(\alpha,x)
 =\frac{\theta'(0)\theta(\alpha+x)}
        {\theta(\alpha)\theta(x)}
\]
gives
\[
\PhiK(\zeta,z)\PhiK(\eta,w)
=
\PhiK(\zeta-\eta,z)\PhiK(\eta,z+w)
+
\PhiK(\eta-\zeta,w)\PhiK(\zeta,z+w).
\]
In this normalization the Pl\"ucker identity becomes the Kronecker form
of Fay~\cite[Proposition~5(iii)]{BrownLevin2011}.\footnote{The Pl\"ucker relation is equation~(6), p.~116, in the
circulating Rokko version.  The 2008 EMS edition is cited here.}
To write it as the scalar associative Yang--Baxter equation (AYBE), set
\[
 \mathsf r_\Phi(u,v;x,y)=\PhiK(u-v,x-y).
\]
With
\[
 \zeta=u_1-u_2,\qquad \eta=u_1-u_3,\qquad
 z=x_1-x_2,\qquad w=x_2-x_3,
\]
this is precisely the scalar three-point AYBE, since
\(\zeta-\eta=u_3-u_2\), \(\eta-\zeta=u_2-u_3\), and
\(z+w=x_1-x_3\).

For a finite-dimensional vector space \(V\), let
\(R^\hbar(z)\in\operatorname{End}(V\otimes V)\).  The symbol
\(R_{ab}\) denotes its action on tensor factors \(a,b\) of
\(V^{\otimes3}\), with the identity on the remaining factor; put
\(z_{ab}=z_a-z_b\).  Product order matters for these operators.  In a standard two-parameter notation one form of
the associative Yang--Baxter equation is
\[
 R_{12}^{\hbar}(z_{12})R_{23}^{\eta}(z_{23})
 =R_{13}^{\eta}(z_{13})R_{12}^{\hbar-\eta}(z_{12})
 +R_{23}^{\eta-\hbar}(z_{23})R_{13}^{\hbar}(z_{13}),
\]
whereas the product-reversed equation---the opposite, or adjoint, AYBE in
the convention used here---is
\[
 R_{23}^{\eta}(z_{23})R_{12}^{\hbar}(z_{12})
 =R_{12}^{\hbar-\eta}(z_{12})R_{13}^{\eta}(z_{13})
 +R_{13}^{\hbar}(z_{13})R_{23}^{\eta-\hbar}(z_{23}).
\]
Here ``adjoint'' means passage to the opposite algebra; it is not a
Hermitian adjoint.  For the scalar Kronecker function the products commute,
so the two orientations collapse to the same Fay identity.  At the
constant level one can see the effect of reversing the products directly.
Only in these constant equations,
\(r\) denotes an element of \(\mathcal B\otimes\mathcal B\), where
\(\mathcal B\) is a unital associative algebra.  It is distinct from the
scalar coupling of the differential operators.  If
\(r=\sum_\nu a_\nu\otimes b_\nu\), then
\[
r^{12}=r\otimes1,\qquad r^{23}=1\otimes r,\qquad
r^{13}=\sum_\nu a_\nu\otimes1\otimes b_\nu.
\]
All products below belong to \(\mathcal B^{\otimes3}\).  Set
\[
 \begin{aligned}
 \mathcal A(r)
 &=r^{13}r^{12}-r^{12}r^{23}+r^{23}r^{13},\\
 \mathcal A^{\mathrm{op}}(r)
 &=r^{12}r^{13}-r^{23}r^{12}+r^{13}r^{23}.
 \end{aligned}
\]
The \emph{Classical Yang--Baxter Equation} (CYBE) is
\(\operatorname{CYBE}(r)=0\), where \(\operatorname{CYBE}(r)\) denotes
the sum of three commutators in the following identity:
\[
 \mathcal A^{\mathrm{op}}(r)-\mathcal A(r)
 =[r^{12},r^{13}]+[r^{12},r^{23}]+[r^{13},r^{23}]
 =\operatorname{CYBE}(r).
\]
Consequently the simultaneous vanishing of the two associative
orientations implies the classical Yang--Baxter equation.  This elementary
comparison also clarifies the CF mechanism: the commutator of two Cramer
ratios compares the two possible normal-ordering orientations, while Fay
provides the identity involving three particle indices
\cite{Polishchuk2002,OdesskiiRubtsovSokolov2014,LOZTwoPlanck2016}.

The determinant proofs in \cite{EnriquezRubtsov2003,OdesskiiRubtsov2008}
also use identities among determinants of orders three and four.
Here order \(k\) means the determinant of a \(k\times k\) matrix;
these identities are cubic because each term is a product of three
determinants.  They arise in the proof of Poisson commutativity of
determinant ratios.  Odesskii--Rubtsov explicitly connected the genus-one
Fay identity with AYBE in their discussion of the elliptic example
\cite[Section~4.3]{OdesskiiRubtsov2008}.  In the present paper, its scalar
form enters the explicit quantum commutator calculation.

The same three-particle geometry also enters through elliptic addition.
Frobenius--Stickelberger determinants express the elliptic group law as
finite linear algebra \cite{FrobeniusStickelberger1877}.  Buchstaber,
Leikin, and Enolskii later used the Sylvester--Desnanot--Jacobi identity to
generate a hierarchy of differential determinants whose final Pfaffian
is the hyperelliptic sigma addition theorem \cite{BLE1997}.  In genus one
their three-point condition says that three secant slopes coincide, which
is again the vanishing of the \(3\times3\)
Frobenius--Stickelberger determinant.  Quotients of successive determinants
in their construction satisfy a two-dimensional Toda equation, as we recall
in Section~\ref{sec:sylvester-bridge}.

This addition-law viewpoint has a broad integrable history.  Buchstaber and
Perelomov used a three-point differential determinant in the functional
equation arising from the quantum three-body product ansatz
\cite{BuchstaberPerelomov1996}.  Buchstaber, Felder, and Veselov, and later
Buchstaber and Veselov, connected the same elliptic functional mechanism
with generalized Dunkl operators, elliptic genera, integrable
correspondences, and multivalued groups
\cite{BFV1994,BuchstaberVeselov1996,BuchstaberVeselovIMRN1996}.
Recent work on algebraic two-valued laws and their Chazy,
Dubrovin--Frobenius, and Yang--Baxter structures continues this line
\cite{BuchstaberGaiurRubtsov2026,BuchstaberKornevRubtsov2026}.

There is also a matrix-valued continuation.  The Baxter--Belavin
\(R\)-matrix satisfies a noncommutative Fay identity, and the work of
Levin, Olshanetsky, and Zotov uses this associative Yang--Baxter mechanism
to construct elliptic Lax pairs, noncommutative tops, and related
Painlev\'e and Gaudin systems
\cite{LOZ2015,LOZTwoPlanck2016,LOZTops2016}.

V.R.'s webinar lecture \cite{Roubtsov2021Slides} also related the Riemann,
Kronecker, and associative Yang--Baxter forms of the identity to Zagier's
period relations and the \(A_\infty\) viewpoint
\cite{Zagier1991,Polishchuk2002}.  Here the link with the quantum CF
determinant can be read off from a single term of its commutator.  When
two distinct edges meet at one particle index, the term involves three
particles.  Their three cyclic differences sum to zero, precisely the
condition for the Frobenius--Stickelberger determinant to vanish.

\section{Theta functions and separated row determinants}

Passing from rational to elliptic interpolation changes both the
evaluation matrix and the scalar identity used to exchange two spectral
operators.  To compare the determinants we fix the theta normalization
and the order of multiplication within each particle row.

\subsection{Theta functions: additive and multiplicative notation}\label{sec:theta-notation}

Fix \(\tau\in\C\) with \(\operatorname{Im}\tau>0\), and set
\[
\Lambda=\mathbb Z+\tau\mathbb Z,\qquad
E_\tau=\C/\Lambda,\qquad p=e^{2\pi i\tau}.
\]
Thus \(0<|p|<1\).  We use the following normalization of the odd
Jacobi theta function:
\[
\theta(z)=2e^{\pi i\tau/4}\sin(\pi z)
\prod_{m=1}^{\infty}
(1-p^m)\bigl(1-2p^m\cos(2\pi z)+p^{2m}\bigr).
\]
It is entire, has simple zeros precisely at the points of \(\Lambda\),
and satisfies
\[
\begin{aligned}
\theta(-z)&=-\theta(z),\qquad \theta(z+1)=-\theta(z),\\
\theta(z+\tau)&=-e^{-\pi i\tau-2\pi iz}\theta(z).
\end{aligned}
\]
The adjective \emph{odd} refers to the first identity.  The other two
identities describe quasiperiodicity: translation by a lattice period
multiplies the function by the indicated factor.  Accordingly, \(\theta\)
represents a section of a line bundle over \(E_\tau\), whose construction
is recalled in Section~\ref{sec:theta-bundles}.  Primes denote derivatives
in the additive argument \(z\), with \(\tau\) fixed.

For \(k\in\mathbb Z_{\geq0}\), the finite and infinite
\(p\)-Pochhammer symbols are
\[
(a;p)_k=\prod_{m=0}^{k-1}(1-ap^m),\qquad
(a;p)_\infty=\prod_{m=0}^{\infty}(1-ap^m),
\]
with \((a;p)_0=1\).  The multiplicative theta function is
\[
\theta_p(X)=(X;p)_\infty(p/X;p)_\infty,
\qquad X\in\C^\times=\C\setminus\{0\}.
\]
Its product expansion gives
\[
\theta_p(pX)=\theta_p(X^{-1})=-X^{-1}\theta_p(X).
\]
Additive and multiplicative arguments are related by \(X=e^{2\pi iz}\).
For the chosen normalization,
\begin{equation}\label{eq:theta-additive-multiplicative}
\theta(z)=c_\theta(\tau)e^{-\pi iz}\theta_p(X),
\qquad c_\theta(\tau)=i e^{\pi i\tau/4}(p;p)_\infty\ne0.
\end{equation}
These are the standard Jacobi product and quasiperiodicity formulas,
with the additive argument rescaled by \(\pi\) \cite{DLMF}.
Multiplication of \(\theta\) by a nonzero constant does not change the
theta quotients or logarithmic derivatives used below.
The parameter \(p\) is called the \emph{elliptic nome}.  The symbol \(q\)
in multiplicative difference formulas is a scalar shift parameter,
distinct from \(p\) and from the particle coordinates \(q_i\).

The functions \(\wp\) and \(\sigma\) are the Weierstrass functions for
\(\Lambda\), normalized by
\(\wp(z)=z^{-2}+O(z^2)\), \(\sigma(z)=z+O(z^5)\), and
\(\wp=-(\log\sigma)''\).  We fix the constant \(c_\tau\) by
\[
(\log\theta)''(z)=c_\tau-\wp(z).
\]

\subsection{Notation and operator conventions}\label{sec:conventions}

The integer \(n\geq2\) is both the number of particles and the size of the
interpolation matrix; this is the meaning of \emph{rank} in the determinant
statements.

Logarithms and nonintegral powers are initially taken on simply connected
open sets avoiding their zeros and poles.  The coupling \(r\) is a complex
number.  Spectral parameters such as \(u,v\) commute with all operators.

Write \(\partial_i=\partial/\partial q_i\),
\(Q=\sum_iq_i\), and
\[
\partial_Q=\frac1n\sum_i\partial_i,
\qquad \delta_i=\partial_i-\partial_Q.
\]
The sum \(Q\) is taken in the chosen local lifts of the particle
coordinates to \(\C\).  The derivative \(\partial_Q\) corresponds to
\(q_i\mapsto q_i+t/n\) for every \(i\): it increases \(Q\) by
\(t\) and preserves every relative difference.  Thus
\(\partial_Q Q=1\).  A \emph{relative} coefficient depends only
on these differences.  Operator products mean composition, acting on the
function to their right, and \([A,B]=AB-BA\).
\emph{Normal ordering} places multiplication coefficients to the left of
derivatives, using \(\partial_i h=h\partial_i+\partial_i(h)\).
A scalar \emph{gauge transformation} is conjugation \(A\mapsto hAh^{-1}\)
by a locally nonzero function \(h\).  On a simply connected open set of
particle coordinates, a nonvanishing function \(F\) defines the connection
\[
\nabla^F=d+r\,d\log F
\]
on the trivial line bundle, where \(d\) is the exterior derivative.
Its component in the direction \(\partial_i\) is
\(\partial_i+r\partial_i\log F\).  The covariant derivatives defined
later from the determinant or its relative factor have this local meaning.

A \emph{matching} on \(N=\{1,\ldots,n\}\) is a set of unordered pairs
with no repeated index.  Its set of indices is denoted by \(V(M)\).
For a tuple of commuting operators \((A_i)_{i\in I}\), set
\[
e_d((A_i)_{i\in I})=
\sum_{\substack{J\subseteq I\\|J|=d}}\prod_{j\in J}A_j,
\]
We abbreviate \(e_d((L_i)_{i\in N})\) to \(e_d(L)\),
with \(e_0=1\) and \(e_d=0\) for \(d<0\) or \(d>|I|\).
An empty product is one.  The set \(\Pi(S)\) consists of all partitions
of \(S\) into nonempty disjoint subsets, called blocks.

We use \emph{Capelli identity} for a determinant formula that includes
the correction terms arising from operator composition.
The \emph{Cramer differentiation matrix} of an evaluation matrix is
\(C=X'X^{-1}\), where \(X'_{ia}=\partial_iX_{ia}\).  If
\(v=Xc\) is the vector of values of a section with coefficient vector
\(c\) in the interpolation basis, then \(Cv=X'c\) is the vector of
its first derivatives in the chosen frames.  The section space and
evaluation map are defined in Section~\ref{sec:theta-bundles}.
All inverses and normalized determinant identities are considered where
their denominators are nonzero, and then as meromorphic identities.

\subsection{Ore extensions and operator algebras}\label{sec:ore}

An \emph{Ore extension} specifies how an operator is moved past its
coefficients \cite{Ore1933}.  Let \(\mathcal A\) be a unital associative
\(\C\)-algebra, let \(\varphi:\mathcal A\to\mathcal A\) be a unital
algebra endomorphism, and let \(d:\mathcal A\to\mathcal A\) be a
\(\C\)-linear map satisfying the twisted Leibniz rule
\[
d(ab)=\varphi(a)d(b)+d(a)b.
\]
Such a map is called a \(\varphi\)-derivation.  The extension
\(\mathcal A[Z;\varphi,d]\) consists of finite sums
\(\sum_{k=0}^m a_kZ^k\), with unique coefficients on the left.
Addition is termwise; multiplication is determined by
\begin{equation}\label{eq:ore-rule}
Za=\varphi(a)Z+d(a),\qquad a\in\mathcal A.
\end{equation}
The twisted Leibniz rule makes this multiplication compatible with
\(Z(ab)=(Za)b\).  The two cases used here are differential operators,
with \(\varphi=\mathrm{id}\), and finite shifts, with \(d=0\).

\paragraph{Differentiation and normal ordering.}
Let \(\mathcal F\) be the field of meromorphic functions of the lifted
coordinates \((q_1,\ldots,q_n)\) on \(\C^n\).  Adjoin commuting
symbols \(\partial_i\) with relations
\[
\partial_i a=a\partial_i+\frac{\partial a}{\partial q_i},
\qquad [\partial_i,\partial_j]=0,\qquad a\in\mathcal F.
\]
Adjoining these symbols one at a time gives an \emph{iterated Ore
extension}.  Its elements are differential operators with unique finite
expansions
\[
\sum_{\nu\in\mathbb Z_{\geq0}^n}
a_\nu\partial_1^{\nu_1}\cdots\partial_n^{\nu_n},
\qquad a_\nu\in\mathcal F.
\]
The commutation rule moves every coefficient to the left and defines
the normal ordering used throughout the paper.  For example,
\[
\partial_i^2\circ a
=a\partial_i^2+2\frac{\partial a}{\partial q_i}\partial_i
+\frac{\partial^2a}{\partial q_i^2}.
\]
In one variable, replacing \(\partial\) by \(\partial+b\), for a
multiplication coefficient \(b\), preserves this rule.  This explains
why local covariant derivatives also satisfy the differential Ore
relation.  Nonintegral powers of theta functions used for scalar
conjugation are still chosen on local charts as in
Section~\ref{sec:conventions}.

\paragraph{Particle rows and determinant constructions.}
Let \(\mathcal F_i\) consist of meromorphic functions of \(q_i\) alone.
The differential Ore algebra in row \(i\) is
\[
\mathcal O_i=\mathcal F_i[\partial_i;\mathrm{id},d/dq_i].
\]
These algebras act on functions of all particle coordinates.  Their
images commute for different rows; equivalently, their joint action
comes from \(\bigotimes_{i=1}^n\mathcal O_i\).  This is the
Cartier--Foata separation used in the next subsection.  In a chosen
theta frame, the first-order row operator is
\[
T_s^{(i)}(u)
=s(q_i)(\partial_i+u)+rs'(q_i)
=(\partial_i+u)\circ s(q_i)+(r-1)s'(q_i).
\]
The last equality is precisely the differential Ore rule.  Taking row
determinants of these entries, and then normal ordering their products,
produces the Cramer and Capelli expressions studied below.  After
normalization, their coefficients may depend on several particles;
the separated-row condition concerns the original entries.

\paragraph{Inverses and localization.}
The inverses used in our displayed determinant ratios are meromorphic
coefficients: \(\Delta^{-1}\) is multiplication by the reciprocal
determinant, and \(X^{-1}=\operatorname{adj}(X)/\det X\), where
\(\operatorname{adj}(X)\) is the transpose of the cofactor matrix.
They obey the same Ore rule, for example
\[
\partial_i\circ h^{-1}
=h^{-1}\partial_i-h^{-2}\frac{\partial h}{\partial q_i}.
\]
A \emph{skew field} is a division ring whose multiplication need not
commute.  Forming such a ring of fractions from a noncommutative domain
is a separate construction, called \emph{Ore localization}: right
fractions \(ab^{-1}\) can be formed when any two nonzero elements have
a common nonzero right multiple, the right Ore condition.  Enriquez and Rubtsov use this
framework in their theorem on commuting families in skew fields
\cite{EnriquezRubtsov2003}.  The concrete formulas
here retain differential operators and invert the stated scalar
coefficients.  Finite-shift Ore extensions are specified in
Section~\ref{sec:ore-difference}; the formal relative version is
described in Appendix~\ref{sec:koszul}.

\subsection{Cartier--Foata, Manin, and q-Manin matrices}

In the row convention adapted to
particle variables, a matrix \(C=(c_{ia})\) is of Cartier--Foata type if
\[
[c_{ia},c_{jb}]=0\qquad (i\ne j).
\]
This is the matrix form of the partial-commutation principle developed by
Cartier and Foata in their noncommutative MacMahon theory
\cite{CartierFoata1969}.  We write \(\rdet C\) for the \emph{row determinant}: the determinant
expansion with its factors multiplied in increasing row order,
\[
\rdet C
=
\sum_{\sigma\in S_n}(-1)^\sigma
c_{1\sigma(1)}c_{2\sigma(2)}\cdots c_{n\sigma(n)}.
\]
Here \(S_n\) is the group of permutations of \(\{1,\ldots,n\}\),
and \((-1)^\sigma\) is the sign of the permutation \(\sigma\).
The abbreviation \(\rdet\) specifies this ordering even when the
entries do not commute.  Every monomial contains one entry from each row.
The Cartier--Foata
relations are therefore exactly what permits the row factors to pass one
another in the Laplace and Cramer manipulations, while leaving the
noncommutativity inside each particle algebra untouched.

Manin's quadratic-matrix formalism weakens this hypothesis.  In the same
convention, a Manin matrix \(M=(M_{ia})\) satisfies
\[
[M_{ia},M_{ka}]=0,
\qquad
[M_{ia},M_{kb}]=[M_{ka},M_{ib}]
\]
for all admissible indices, with \(i\ne k\) in the first relation
\cite{Manin1987,ChervovFalquiRubtsov2009}.  A Cartier--Foata matrix is
therefore a particularly rigid Manin matrix: both cross commutators in the
second relation vanish separately.  This inclusion explains why familiar
determinantal statements---Cramer identities, Pl\"ucker relations,
Sylvester condensation, and Capelli-type formulas---reappear naturally in
the CF setting \cite{ChervovFalqui2008,ChervovFalquiRubtsov2009}.
The Manin relations apply to one matrix.  Commutativity of the spectral Cramer ratios requires the
additional compatibility between the two spectral parameters of \(M(u)\) and \(M(v)\).

The \(q\)-Manin construction replaces ordinary antisymmetry by Hecke
\(q\)-antisymmetry and retains \(q\)-versions of the MacMahon, Cramer,
Jacobi, and Sylvester identities
\cite{ChervovFalquiRubtsovSilantyev2014}.  It is consequently the natural
algebraic intermediary between the differential CF determinant and its
multiplicative Ruijsenaars continuation.

Elliptic Manin matrices occur, for example, in the dynamical
Felder--Gaudin construction \cite{RubtsovSilantyevTalalaev2009}.
Our theta-interpolation matrix has commuting particle rows.  Its same-row
commutator is a Wronskian, and its finite-shift exchange is governed by
the scalar Ruijsenaars identity.

\subsection{The rational model and the elliptic passage}

The construction is easiest to recognize in its rational form.  Use the
monomial evaluation matrix with exponents \(\nu_j=n-j\), and write
\[
E_i=x_i\frac{\partial}{\partial x_i},
\qquad
\Delta_n=\det[x_i^{\nu_j}]_{i,j=1}^{n}
       =\prod_{i<j}(x_i-x_j).
\]
Replacing the \(j\)-th monomial in row \(i\) by the differential
operator \(x_i^{\nu_j}(E_i+u+r\nu_j)\) gives
\[
\Omega_n^{(r)}(u)
=
\rdet\left[
x_i^{\nu_j}(E_i+u+r\nu_j)
\right]_{i,j=1}^{n},
\qquad
D_n^{(r)}(u)=\Delta_n^{-1}\Omega_n^{(r)}(u).
\]
Let \(M(u)\) denote the operator matrix inside this row determinant.
Set \(X_{ij}=x_i^{\nu_j}\), \(Y_{ij}=\nu_jx_i^{\nu_j}\), and
\(P_E=\operatorname{diag}(E_1,\ldots,E_n)\).  For a test function \(h\),
differentiating the product \(X_{ij}h\) gives
\[
E_i(X_{ij}h)=X_{ij}E_i(h)+Y_{ij}h.
\]
Thus \(E_i\circ X_{ij}=X_{ij}E_i+Y_{ij}\) as differential operators.
Entry by entry, this implies
\[
\begin{aligned}
\bigl((uI+P_E)X+(r-1)Y\bigr)_{ij}
&=X_{ij}(E_i+u)+rY_{ij}\\
&=x_i^{\nu_j}(E_i+u+r\nu_j)=M_{ij}(u).
\end{aligned}
\]
On the set where \(X\) is invertible, we therefore obtain
\[
M(u)=(uI+\mathcal K)X,
\qquad \mathcal K=P_E+(r-1)YX^{-1}.
\]
The products are compositions of differential operators.  Consequently
this matrix factorization alone does not justify replacing
\(\Delta_n^{-1}\rdet M(u)\) by an ordinary row determinant of
\(uI+\mathcal K\).  The correction terms caused by moving coefficients
past derivatives are the determinant-ordering issue addressed below.

The rational family motivates the elliptic construction.  Its spectral
commutativity is equivalently the ordered relation
\[
\Omega_n^{(r)}(u)\Delta_n^{-1}\Omega_n^{(r)}(v)
=\Omega_n^{(r)}(v)\Delta_n^{-1}\Omega_n^{(r)}(u).
\]
The local input is the family of operators, affine in the spectral parameter,
\[
T_d(u)=x^d(E+u+rd),\qquad E=x\partial_x.
\]
Here the differential Ore derivation is \(x\,d/dx\): for a meromorphic
coefficient \(a(x)\),
\[
E\circ a(x)=a(x)E+xa'(x),\qquad
E\circ x^d=x^d(E+d).
\]
Theta sections replace the monomials in the elliptic problem.  The
derivation becomes \(d/dq\), and composition uses the same Ore
construction from Section~\ref{sec:ore}.

\subsection{The elliptic evaluation matrix and its kernel}

Fix a degree-\(n\) line bundle on \(E_\tau\).  Choose a basis of its
theta sections, denoted by \(\vartheta_0,\ldots,\vartheta_{n-1}\).  Their evaluation matrix is
\[
X^{\rm ell}_{ij}=\vartheta_{j-1}(q_i).
\]
The corresponding Cramer differentiation matrix is the elliptic counterpart of the
rational Lax matrix.  After a diagonal gauge transformation, its
off-diagonal part is governed by the same Kronecker kernel that appears in
Krichever's elliptic Calogero--Moser matrix \cite{Krichever1980},
\[
L^{\rm Kr}_{ij}(z)
=
p_i\delta_{ij}
+
\kappa_{\rm L}(1-\delta_{ij})\PhiK(z,q_i-q_j).
\]
Here \(p_i=\partial_i\), \(\kappa_{\rm L}\) denotes the Lax coupling,
and \(\delta_{ij}\) is the Kronecker delta.
The diagonal entries are explicitly \(C_{ii}=\partial_i\log\det X^{\rm ell}\)
in the chosen theta frames.  Section~\ref{sec:theta-bundles} defines these
frames and distinguishes ordinary differentiation from a covariant derivative
on the line bundle.

For an external spectral argument \(z\) held fixed, the Krichever kernel satisfies
\[
[p_i,\PhiK(z,q_j-q_k)]
=
(\delta_{ij}-\delta_{ik})
\,\partial_x\PhiK(z,x)\big|_{x=q_j-q_k}.
\]
In the Frobenius frame \(z=Q-\xi\), differentiation at fixed \(\xi\)
adds \(\partial_z\PhiK(z,q_j-q_k)\) to the right-hand side for every \(i\).
The coefficient used in the matching formula is the contraction
\(C_{jk}C_{kj}+a''(Q)=c_\tau-\wp(q_j-q_k)\).  Its spectral dependence
cancels, so only differentiation at \(j\) or \(k\) contributes.

The product of the two opposite off-diagonal kernels is
\[
\PhiK(z,q)\PhiK(z,-q)
=
\wp(z)-\wp(q),
\]
whereas the crossing weight for a finite shift is a quotient of two
values of the multiplicative Kronecker kernel of Section~\ref{sec:source},
\[
\Phi^{\rm ell}_{q,t;p}(X)
=t\,\frac{\mathcal K_p(t,X)}{\mathcal K_p(t,qX/t)}.
\]
In a product of two difference operators, the particles shifted once
split into two subsets according to which operator moves them.  Up to
a common normalization, each pair crossing this split contributes the
weight above.  Reversing the operator order exchanges the two subset sizes.

\section{Ruijsenaars subset-sum identity}\label{sec:source}

For nonzero parameters \(q,t\), the pair weight is
\[
\Psi_{q,t;p}(X)
=
\frac{\theta_p(tX)}{\theta_p(X)}
\frac{\theta_p(qX/t)}{\theta_p(qX)},
\qquad
\Phi^{\rm ell}_{q,t;p}(X)=t\Psi_{q,t;p}(X).
\]
Introduce the multiplicative Kronecker kernel
\[
\mathcal K_p(A,X)
=
\kappa_p\frac{\theta_p(AX)}
{\theta_p(A)\theta_p(X)},
\qquad \kappa_p\ne0.
\]
The normalization constant cancels from the quotient formula
\begin{equation}\label{eq:Phiell-AYBE-cross-ratio}
\Phi^{\rm ell}_{q,t;p}(X)
=
t\,\frac{\mathcal K_p(t,X)}
        {\mathcal K_p(t,qX/t)}.
\end{equation}
Thus \(\Phi^{\rm ell}\) is built directly from the scalar genus-one AYBE
solution \(\mathcal K_p\), by the quotient displayed above.  In additive notation the same
statement is
\[
\frac{\theta(x-\alpha)\theta(x-\beta)}
     {\theta(x)\theta(x-\alpha-\beta)}
=
\frac{\PhiK(-\alpha,x)}
     {\PhiK(-\alpha,x-\beta)}.
\]
The uncontracted kernel \(\PhiK\) satisfies the scalar AYBE/Fay relation
displayed in the introduction.  The subset identity requires a sum of
products of these quotients.  We give its residue proof below.

For \(x=(x_1,\ldots,x_m)\in(\C^\times)^m\), set
\([m]=\{1,\ldots,m\}\).  Define \(F_a\) by summing over subsets of
cardinality \(a\); each subset contributes a product over pairs with one
index inside it and the other outside:
\[
F_a(x;q,t,p)
=
\sum_{\substack{I\subseteq[m]\\ |I|=a}}
\prod_{\substack{i\in I\\j\notin I}}
\Phi^{\rm ell}_{q,t;p}(x_i/x_j).
\]

\begin{theorem}[Ruijsenaars subset-sum identity]\label{result:01}
For \(0\leq a\leq m\), and away from the polar divisors of the
summands,
\[
F_a(x;q,t,p)=F_{m-a}(x;q,t,p).
\]
The equality then extends meromorphically to all parameters for which the
two sides are defined.
\end{theorem}

\begin{proof}
We prove the classical source identity of Ruijsenaars
\cite{Ruijsenaars1987,HallnasEtAl2021} in additive coordinates.  Put
\(d=-\alpha\), \(h=-\alpha-\beta\), and write
\[
w(x)=\frac{\theta(x+d)\theta(x+h-d)}{\theta(x)\theta(x+h)},\qquad
S_{m,a}(z)=\sum_{\substack{I\subseteq[m]\\|I|=a}}
              \prod_{\substack{i\in I\\j\notin I}}w(z_i-z_j).
\]
The multipliers of the theta factors cancel, so \(w\) is elliptic.
Oddness of \(\theta\) gives \(w(-h-x)=w(x)\).
Let \(B_{m,a}=S_{m,a}-S_{m,m-a}\).  It vanishes for \(a=0,m\),
including the empty configuration.  Suppose \(0<a<m\) and take generic
parameters and generic values of the other coordinates.  As a function
of \(z_i\), the only possible poles are simple and occur at
\(z_i-z_j=0,\pm h\) modulo periods.

At \(z_i=z_j\), interchange \(i\) and \(j\) in a subset containing
exactly one of them.  The other factors agree on the divisor and the
two crossing factors have opposite residues.  Thus each sum is regular
there.  At \(z_i=z_j-h\), a pole requires \(i\in I\), \(j\notin I\).
For each \(k\ne i,j\), the incident factor is \(w(z_k-z_j)\) when
\(k\in I\) and \(w(z_i-z_k)\) otherwise.  These values agree on the
divisor by the reflection formula above.  Consequently the residue of
\(B_{m,a}\) is
\[
\bigl(\operatorname*{res}_{x=-h}w(x)\bigr)
\prod_{k\ne i,j}w(z_k-z_j)\,
B_{m-2,a-1}\bigl((z_k)_{k\ne i,j}\bigr).
\]
It vanishes by induction on \(m\).  Interchanging \(i,j\) treats the
divisor \(z_i=z_j+h\).  The difference is now holomorphic and elliptic
in each coordinate, hence constant.  Negating all coordinates and
complementing the subset gives \(S_{m,a}(-z)=S_{m,m-a}(z)\), so this
constant is zero.  Meromorphic continuation removes the genericity
assumptions wherever the expressions are defined.

Set
\[
x_i=e^{2\pi iz_i},
\qquad
t=e^{-2\pi i\alpha},
\qquad
q/t=e^{-2\pi i\beta}.
\]
Put \(s=z_i-z_j\) and \(X=e^{2\pi is}=x_i/x_j\).
Formula~\eqref{eq:theta-additive-multiplicative} gives the explicit conversion
\[
\frac{\theta(s-\alpha)\theta(s-\beta)}
     {\theta(s)\theta(s-\alpha-\beta)}
=\frac{\theta_p(tX)\theta_p(qX/t)}
      {\theta_p(X)\theta_p(qX)}
=\Psi_{q,t;p}(X).
\]
The constant factors cancel.  The exponential factors also cancel because
\((s-\alpha)+(s-\beta)-s-(s-\alpha-\beta)=0\).  Passing from \(\Psi\) to the CF normalization
\(\Phi^{\rm ell}=t\Psi\) multiplies every summand of either side by
\[
t^{a(m-a)}.
\]
The factor is the same on the two sides because \(a(m-a)=(m-a)a\).
This proves the asserted identity.
\end{proof}

The identity holds for independent particle coordinates.  In particular,
the subset sums carry no constraint on their total coordinate.

The trigonometric degeneration is an immediate check.  Since
\(\theta_p(X)\to1-X\) as \(p\to0\),
\[
\Phi^{\rm ell}_{q,t;0}(X)
=
t\frac{1-tX}{1-X}\frac{1-qX/t}{1-qX}.
\]
For \(X=x/y\) this becomes
\[
\Phi^{\rm ell}_{q,t;0}(x/y)
=
\frac{tx-y}{x-y}\frac{qx-ty}{qx-y},
\]
which is exactly the rational/trigonometric spectral CF kernel.  For
\(m=3\), the source identity reads
\[
\Phi_{12}\Phi_{13}
+\Phi_{21}\Phi_{23}
+\Phi_{31}\Phi_{32}
=
\Phi_{12}\Phi_{32}
+\Phi_{13}\Phi_{23}
+\Phi_{21}\Phi_{31},
\]
where \(\Phi_{ij}=\Phi^{\rm ell}_{q,t;p}(x_i/x_j)\).  This is already a
nontrivial genus-one identity because generally \(\Phi_{ij}\ne\Phi_{ji}\).
This six-term identity is the \(m=3\) case of the proved subset-sum
identity.  Formula~\eqref{eq:Phiell-AYBE-cross-ratio} expresses each of its
weights as a quotient of Kronecker functions.  No additional factorization
of its numerator is needed for the commutativity proof below.

\section{Exact theta-Cramer and local Ore structure}\label{sec:theta-bundles}

\paragraph{The line bundle and the interpolation problem.}
Fix \(\xi\in\C\).  Over the elliptic curve \(E_\tau\), let
\(L=L_{n,\xi}\) be the quotient of \(\C\times\C\) by
\[
\begin{aligned}
(z,v)&\sim(z+1,(-1)^n v),\\
(z,v)&\sim
\bigl(z+\tau,(-1)^n e^{-\pi in\tau-2\pi inz+2\pi i\xi}v\bigr).
\end{aligned}
\]
The projection is \([z,v]\mapsto[z]\); its fibre \(L_{[z]}\) is a
one-dimensional complex vector space.  A holomorphic section is
represented on the universal cover \(\C\) by an entire function \(s\)
satisfying
\[
s(z+1)=(-1)^n s(z),\qquad
s(z+\tau)=(-1)^n e^{-\pi in\tau-2\pi inz+2\pi i\xi}s(z).
\]
For example, \(\prod_{\nu=1}^n\theta(z-a_\nu)\) is such a section
when \(\sum_\nu a_\nu=\xi\).  It has \(n\) zeros counted with
multiplicity on \(E_\tau\); thus the degree of \(L\) is \(n\).
The Riemann--Roch theorem gives \(\dim H^0(E_\tau,L)=n\), where
\(H^0(E_\tau,L)\) denotes the space of holomorphic sections.  This
description by multipliers is the standard theta line-bundle construction
\cite[Lecture~3]{DolgachevModular}.
The class of \(\xi\) modulo \(\Lambda\) parametrizes the isomorphism
class of \(L\) among degree-\(n\) line bundles; it is the
\emph{Picard parameter} used below.

Choose a basis \(s_0,\ldots,s_{n-1}\) of this space.  Theta interpolation
means finding a section with prescribed values \(v_i\in L_{q_i}\) at
the points \(q_1,\ldots,q_n\).  The evaluation map is
\[
\operatorname{ev}_{q}:H^0(E_\tau,L)\longrightarrow
\bigoplus_{i=1}^n L_{q_i},\qquad
s\longmapsto(s(q_1),\ldots,s(q_n)).
\]
A local frame is a nowhere-vanishing section used to identify each nearby
fibre with \(\C\).  In the frames supplied by the chosen lifts of the
points to \(\C\), the evaluation map has matrix \(X^{\rm ell}\).
Vakulenko~\cite[Section~2, Eqs.~(16)--(17)]{Vakulenko1999} identifies
this theta evaluation matrix with the elliptic intertwining matrix,
up to transpose and scalar normalization. In his construction the
Picard parameter varies. The Fourier--Mukai transform of
\(\mathcal O_{E_\tau}\subset\mathcal O_{E_\tau}(D)\), where
\(D=\sum_i[q_i]\), gives an elementary modification supported at the
trivial degree-zero twist. For our evaluation divisor \(D\), his
spectral variable is \(z_{\rm V}=\xi-Q\).
The Frobenius determinant formula in these frames reads
\[
\det X^{\rm ell}=C_0\theta(Q-\xi)
\prod_{i<j}\theta(q_i-q_j),\qquad C_0\ne0.
\]
Here \(C_0\) depends on the chosen basis, \(\tau\), and \(\xi\),
but not on the particle coordinates.  To see this, let
\(D=\sum_i[q_i]\) for distinct evaluation points.  The kernel of
evaluation is \(H^0(E_\tau,L(-D))\).  A degree-zero line bundle on
\(E_\tau\) has a nonzero section precisely when it is trivial, so the
kernel is nonzero precisely at \(Q\equiv\xi\pmod\Lambda\).
For generic fixed \(q_j\), \(j\ne i\), the determinant as a section in
\(q_i\) therefore vanishes at the \(n-1\) other evaluation points and at
\(\xi-\sum_{j\ne i}q_j\).  These are \(n\) distinct zeros of a nonzero
degree-\(n\) section.  The theta product has the same zeros and the
same multipliers, so their quotient is holomorphic on the elliptic
curve and constant in \(q_i\).  Applying this to each coordinate gives
the nonzero constant \(C_0\).  Continuation gives the formula also when
some of the zeros coincide.  Hence arbitrary prescribed values
determine a unique section whenever the points are distinct on
\(E_\tau\) and \(Q\not\equiv\xi\pmod\Lambda\).  These conditions
specify the open set on which the inverse evaluation matrix is used.
Primes below mean ordinary derivatives of the scalar representatives
in these frames.  The evaluation and derivative matrices are

\[
X^{\rm ell}_{ia}=s_a(q_i),
\qquad
P=\operatorname{diag}(\partial_{q_1},\ldots,\partial_{q_n}),
\qquad
(X^{\rm ell})'_{ia}=s_a'(q_i).
\]
Using these local scalar representatives, the row entries belong to
the differential Ore algebras \(\mathcal O_i\) of Section~\ref{sec:ore}.
The elliptic replacement of the rational entry \(x^d(E+u+rd)\) is the
first-order operator
\[
T_s^{(i)}(u)
=
s(q_i)(\partial_{q_i}+u)+r s'(q_i),
\qquad
M^{\rm ell}_{ia}(u)=T_{s_a}^{(i)}(u).
\]

\begin{proposition}[Exact theta-Cramer factorization]\label{result:02}
On the open set where \(X^{\rm ell}\) is invertible,
\[
M^{\rm ell}(u)=(uI+\mathcal K^{\rm ell})X^{\rm ell},
\qquad
\mathcal K^{\rm ell}
=
P+(r-1)(X^{\rm ell})'(X^{\rm ell})^{-1}.
\]
\end{proposition}

\begin{proof}
The differential Ore rule of Section~\ref{sec:ore} gives
\[
\partial_{q_i}\circ s_a(q_i)
=
s_a(q_i)\partial_{q_i}+s_a'(q_i).
\]
Consequently,
\[
M^{\rm ell}(u)
=PX^{\rm ell}+uX^{\rm ell}+(r-1)(X^{\rm ell})',
\]
and right multiplication by \((X^{\rm ell})^{-1}\) gives the formula.
\end{proof}

Thus the Cramer factorization is exact.  Its remaining geometric content is
the gauge identification of the off-diagonal part of
\(\mathcal K^{\rm ell}\) with Krichever's elliptic Calogero--Moser Lax
matrix, together with the diagonal logarithmic derivatives
\(C_{ii}=\partial_i\log\det X^{\rm ell}\) in the specified frames.

The local operator algebra is equally explicit.

\begin{proposition}[Wronskian/Ore commutator and row separation]\label{result:03}
For two local theta sections \(f,g\),
\[
\begin{aligned}
[T_f(u),T_g(v)]
={}&(fg'-gf')\partial
+r(fg''-gf'')
+vfg'-ugf'                                                   \\
={}&T_{W(f,g)}\!\left(\frac{u+v}{2}\right)
+\frac{v-u}{2}(fg)',
\end{aligned}
\]
where \(W(f,g)=fg'-gf'\).  Moreover,
\[
[M^{\rm ell}_{ia}(u),M^{\rm ell}_{jb}(v)]=0,
\qquad i\ne j.
\]
\end{proposition}

\begin{proof}
Expand both products using \(\partial h=h\partial+h'\).  The second form
uses \(W'=fg''-gf''\).  If \(i\ne j\), the two entries involve disjoint
pairs \((q_i,\partial_{q_i})\) and \((q_j,\partial_{q_j})\), so their
commutator vanishes.  This is exactly the Cartier--Foata separated-row
condition.
\end{proof}

With \(x=e^q\), so that \(\partial_q=E=x\partial_x\), the
choices \(f=e^{dq}=x^d\), \(g=e^{eq}=x^e\) give the commutator of
the monomial operators introduced above:
\[
[T_d(u),T_e(v)]
=(e-d)T_{d+e}\!\left(\frac{u+v}{2}\right)
+\frac{v-u}{2}(d+e)x^{d+e}.
\]
For \(u=v\), this is
\([T_d(u),T_e(u)]=(e-d)T_{d+e}(u)\).
For theta sections of the same line bundle \(L\), the Wronskian has
the following intrinsic interpretation.

\paragraph{Connections and the Wronskian.}
The translation-invariant vector field \(\partial_z\) on \(\C\)
descends to \(E_\tau\).  A meromorphic connection on \(L\), evaluated
along this field, is a covariant derivative with local expression
\[
(\nabla_{\partial_z}s)_\alpha
=(\partial_z+\omega_\alpha)s_\alpha.
\]
Here \(s_\alpha\) is the scalar representative in a local frame, and
\(\omega_\alpha\) is a meromorphic function.  The connection obeys the
Leibniz rule \(\nabla_{\partial_z}(hs)=h's+h\nabla_{\partial_z}s\).
If representatives on overlapping charts satisfy
\(s_\alpha=g_{\alpha\beta}s_\beta\), then
\[
\omega_\beta=\omega_\alpha+
\frac{\partial_z g_{\alpha\beta}}{g_{\alpha\beta}}.
\]
For example, a nonzero meromorphic section \(t\) determines a connection
by \(\nabla_{\partial_z}t=0\), with
\(\omega_\alpha=-t'_\alpha/t_\alpha\).  These coefficients may have
poles at zeros and poles of \(t\).

The derivatives in the operator formulas above are ordinary derivatives
of scalar representatives in the specified frames.  For two sections
\(f,g\) of \(L\), the connection coefficient cancels in
\[
f\nabla_{\partial_z}g-g\nabla_{\partial_z}f=fg'-gf'.
\]
On overlaps this expression is multiplied by \(g_{\alpha\beta}^2\),
so it defines a holomorphic section of \(L^{\otimes2}\), just as
the product \(fg\) does.  This is why products and Wronskians require
the graded theta algebra
\[
\mathcal A_L=\bigoplus_{m\geq0}H^0(E_\tau,L^{\otimes m}).
\]
The cancellation just described concerns sections of the same degree;
it does not define a connection-independent bracket between arbitrary
unequal degrees in this algebra.

\section{The spectral obstruction and its correction in rank two}

The exact Cramer factorization does not by itself imply spectral
commutativity.  To see the missing term, form the interpolation determinant
and its normalized generating operator:
\[
\Delta^{\rm ell}=\det X^{\rm ell},
\qquad
\Omega_n^{\rm ell}(u)=\rdet M^{\rm ell}(u),
\qquad
D_n^{\rm ell}(u)=(\Delta^{\rm ell})^{-1}
\Omega_n^{\rm ell}(u).
\]
Because different rows commute, the row determinant is unambiguous.  The
naive elliptic analogue of the rational spectral CF relation would be
\[
\Omega_n^{\rm ell}(u)(\Delta^{\rm ell})^{-1}
\Omega_n^{\rm ell}(v)
=
\Omega_n^{\rm ell}(v)(\Delta^{\rm ell})^{-1}
\Omega_n^{\rm ell}(u),
\]
equivalently
\([D_n^{\rm ell}(u),D_n^{\rm ell}(v)]=0\).

In a Frobenius frame the total momentum differentiates the factor \(A(Q)\)
in \(\Delta^{\rm ell}\).  Two particles already suffice to see the effect.
For two local sections \(f,g\), the interpolation determinant
and its operator deformation are
\[
\Delta=f(q_1)g(q_2)-g(q_1)f(q_2),
\qquad
\Omega_2(u)=
T_f^{(1)}(u)T_g^{(2)}(u)-T_g^{(1)}(u)T_f^{(2)}(u).
\]
Assume on the chosen local chart that
\[
\Delta=A(Q)B(s),
\qquad
Q=q_1+q_2,
\qquad
s=q_1-q_2,
\]
and put \(a=\log A\), \(b=\log B\).

\begin{theorem}[Rank-two corrected spectral CF relation]\label{result:04}
The exact expansion
\[
D_2(u):=\Delta^{-1}\Omega_2(u)=u^2+uH_1+H_2
\]
has coefficients
\[
H_1
=
\partial_1+\partial_2
+r(\partial_1+\partial_2)\log\Delta
\]
and
\[
H_2
=
\partial_1\partial_2
+r(\partial_2\log\Delta)\partial_1
+r(\partial_1\log\Delta)\partial_2
+r^2\frac{\partial_1\partial_2\Delta}{\Delta}.
\]
Their commutator is
\[
[H_1,H_2]=2r(r-1)a'''(Q).
\]
Define
\[
\widetilde H_2=H_2-r(r-1)a''(Q),
\qquad
\widetilde D_2(u)=u^2+uH_1+\widetilde H_2.
\]
Then
\[
[\widetilde D_2(u),\widetilde D_2(v)]=0
\qquad\text{for all }u,v.
\]
Among scalar corrections depending only on \(Q\), this correction is unique
up to an additive constant on each connected chart.
\end{theorem}

\begin{proof}
Multilinearity of the determinant and separation of the two particle rows
give
\[
\begin{aligned}
\Omega_2(u)={}&u^2\Delta
+u\bigl[\Delta(\partial_1+\partial_2)
+r(\partial_1+\partial_2)\Delta\bigr]                    \\
&+\Delta\partial_1\partial_2
+r(\partial_2\Delta)\partial_1
+r(\partial_1\Delta)\partial_2
+r^2\partial_1\partial_2\Delta,
\end{aligned}
\]
which proves the displayed formulas for \(H_1,H_2\).

Since
\[
\partial_1=\partial_Q+\partial_s,
\qquad
\partial_2=\partial_Q-\partial_s,
\]
set
\[
\mathcal D_Q=\partial_Q+ra'(Q)
\]
and
\[
\mathcal H_s
=
\partial_s^2+2rb'(s)\partial_s
+r^2\bigl(b''(s)+(b'(s))^2\bigr).
\]
Direct normal ordering gives the exact separation
\[
H_1=2\mathcal D_Q,
\qquad
H_2=\mathcal D_Q^2+r(r-1)a''(Q)-\mathcal H_s.
\]
The \(Q\)- and \(s\)-operators commute.  Hence
\[
[H_1,H_2]
=2r(r-1)[\mathcal D_Q,a'']
=2r(r-1)a''',
\]
whereas
\[
\widetilde H_2=\mathcal D_Q^2-\mathcal H_s
\]
commutes with \(H_1\).  Finally,
\[
[\widetilde D_2(u),\widetilde D_2(v)]
=(u-v)[H_1,\widetilde H_2]=0.
\]
If \(c(Q)\) is any scalar correction, then
\([H_1,H_2-c]=2r(r-1)a'''-2c'\).  Thus
\(c-r(r-1)a''\) has zero derivative and is constant on each connected
chart, proving uniqueness.
\end{proof}

Returning to CF order, define
\[
\widetilde\Omega_2(u)
=
\Delta\widetilde D_2(u)
=
\Omega_2(u)-r(r-1)a''(Q)\Delta.
\]
Then the theorem is equivalently
\[
\widetilde\Omega_2(u)\Delta^{-1}\widetilde\Omega_2(v)
=
\widetilde\Omega_2(v)\Delta^{-1}\widetilde\Omega_2(u).
\]

For the Frobenius specialization
\[
\Delta=C\,\theta(Q-\xi)\theta(s),
\]
one has
\[
-\partial_Q^2\log\theta(Q-\xi)
=\wp(Q-\xi)-c_\tau.
\]
Thus, modulo an additive scalar, the correction added to \(H_2\) is
\(r(r-1)\wp(Q-\xi)\).  It vanishes at \(r=0\) and \(r=1\), as expected from
the special ordering \(T_h(u)=(\partial+u)\circ h\) when \(r=1\).  The
statement is local in the theta frames specified in
Section~\ref{sec:theta-bundles}.  The derivative
\(\mathcal D_Q=\partial_Q+ra'(Q)\) is the local covariant derivative
of Section~\ref{sec:conventions}, with \(F=A(Q)\).

\section{Corrected elliptic spectral CF theorem in rank three}

Rank three is the first place where a genuinely elliptic relative
compatibility condition can appear.  Begin with the interpolation
determinant and its row-operator deformation:
\[
\Delta=\det[s_{a-1}(q_i)]_{i,a=1}^3,
\qquad
\Omega_3(u)=\rdet[T_{s_{a-1}}^{(i)}(u)]_{i,a=1}^3.
\]
For \(S\subseteq\{1,2,3\}\), write
\(\partial_S=\prod_{i\in S}\partial_i\).  Separated-row multilinearity
gives the universal identity
\[
\Omega_3(u)
=
\sum_{S\subseteq\{1,2,3\}}
r^{|S|}(\partial_S\Delta)
\prod_{i\notin S}(\partial_i+u).
\]
The subset \(S\) records exactly those rows from which the derivative of
the theta section has been selected.  Dividing by \(\Delta\) turns this
finite subset expansion into the cubic spectral polynomial
\[
D_3(u):=\Delta^{-1}\Omega_3(u)
=u^3+u^2H_1+uH_2+H_3.
\]
With
\[
\alpha_i=\frac{\partial_i\Delta}{\Delta},
\qquad
\alpha_{ij}=\frac{\partial_i\partial_j\Delta}{\Delta},
\qquad
\alpha_{123}=\frac{\partial_1\partial_2\partial_3\Delta}{\Delta},
\]
the quantities \(\alpha_i,\alpha_{ij},\alpha_{123}\) are the normalized
one-, two-, and three-row derivatives of the determinant.  The operator
coefficients are therefore
\[
H_1=\sum_i\partial_i+r\sum_i\alpha_i,
\]
\[
H_2
=
\sum_{i<j}\partial_i\partial_j
+r\sum_i\alpha_i\sum_{j\ne i}\partial_j
+r^2\sum_{i<j}\alpha_{ij},
\]
and
\[
H_3
=
\partial_1\partial_2\partial_3
+r\sum_i\alpha_i\!\!\prod_{j\ne i}\partial_j
+r^2\sum_{i<j}\alpha_{ij}\partial_k
+r^3\alpha_{123},
\]
where \(k\) is complementary to the pair \(i<j\).

Assume the local Frobenius factorization
\[
\Delta
=
A(Q)\prod_{i<j}\theta(q_i-q_j),
\qquad
Q=q_1+q_2+q_3,
\]
up to a nonzero constant gauge factor.  Put
\[
a(Q)=\log A(Q),
\qquad
b(t)=\log\theta(t),
\qquad
\mathcal D_Q=\partial_Q+ra'(Q).
\]

The factor \(A(Q)\) carries the entire dependence on the coordinate sum
when all relative differences are held fixed.  To see
what remains after it is removed, introduce the relative coordinates
\[
x=q_1-q_2,
\qquad
y=q_2-q_3,
\qquad
z=q_1-q_3=x+y,
\]
and
\[
\delta_1=\partial_x,
\qquad
\delta_2=-\partial_x+\partial_y,
\qquad
\delta_3=-\partial_y.
\]
Thus \(\delta_1+\delta_2+\delta_3=0\); these are the three particle
derivatives tangent to the plane on which \(Q\) is fixed.  The logarithm of the
relative theta Vandermonde and its first relative derivatives are
\[
\mathcal B=b(x)+b(y)+b(z),
\qquad
\rho_i=\delta_i\mathcal B,
\]
and the higher normalized derivatives needed for normal ordering are, for
\(i<j\),
\[
c_{ij}=\rho_i\rho_j+\delta_i\rho_j.
\]
The mixed derivative is symmetric, so this does not depend on the ordering
of \(i,j\).  Finally put
\[
\begin{aligned}
c_{123}={}&\rho_1\rho_2\rho_3
+(\delta_1\rho_2)\rho_3
+(\delta_1\rho_3)\rho_2
+(\delta_2\rho_3)\rho_1
+\delta_1\delta_2\rho_3.
\end{aligned}
\]
With these normalized derivatives the second- and third-order relative pieces
take the compact form
\[
R_2
=
\sum_{i<j}\delta_i\delta_j
-r\sum_i\rho_i\delta_i
+r^2\sum_{i<j}c_{ij}
\]
and
\[
R_3
=
\delta_1\delta_2\delta_3
+r\sum_i\rho_i\delta_j\delta_k
+r^2\sum_{i<j}c_{ij}\delta_k
+r^3c_{123},
\]
where in each summand \(\{i,j,k\}=\{1,2,3\}\).

\begin{theorem}[Rank-three corrected spectral CF relation]\label{result:05}
Define
\[
\widetilde H_2
=H_2-3r(r-1)a''(Q)
\]
and
\[
\widetilde H_3
=H_3-r(r-1)a''(Q)H_1-r(r^2-1)a'''(Q),
\]
where \(a''H_1\) means multiplication by \(a''\) on the left, followed by
\(H_1\).  Then
\[
H_1=3\mathcal D_Q,
\qquad
\widetilde H_2=3\mathcal D_Q^2+R_2,
\qquad
\widetilde H_3=\mathcal D_Q^3+\mathcal D_QR_2+R_3,
\]
and
\[
[H_1,\widetilde H_2]
=[H_1,\widetilde H_3]
=[\widetilde H_2,\widetilde H_3]
=0.
\]
Therefore
\[
\widetilde D_3(u)
=u^3+u^2H_1+u\widetilde H_2+\widetilde H_3
\]
satisfies
\[
[\widetilde D_3(u),\widetilde D_3(v)]=0
\qquad\text{for all }u,v.
\]
The correction contains no additional term depending jointly on the
three relative pair differences.
\end{theorem}

\begin{proof}
The displayed universal determinant formula proves the formulas for
\(H_1,H_2,H_3\).  Since the relative theta product is translation
invariant,
\[
\partial_1+\partial_2+\partial_3=3\partial_Q
\]
annihilates its logarithm.  Direct normal ordering gives
\[
[H_1,H_2]=9r(r-1)a'''(Q)
\]
and
\[
\begin{aligned}
[H_1,H_3]={}&
3r(r-1)a'''(Q)(\partial_1+\partial_2+\partial_3) \\
&+9r^2(r-1)a'(Q)a'''(Q)
+3r(r^2-1)a''''(Q).
\end{aligned}
\]
These identities give
\([H_1,\widetilde H_2]=[H_1,\widetilde H_3]=0\).

Substitution of
\(\partial_i=\partial_Q+\delta_i\),
\(\partial_i\log\Delta=a'+\rho_i\), and
\(\sum_i\delta_i=\sum_i\rho_i=0\) yields, term by term, the asserted
separations into \(\mathcal D_Q,R_2,R_3\).  Since the relative operators do
not depend on \(Q\),
\[
[\mathcal D_Q,R_2]=[\mathcal D_Q,R_3]=0.
\]
It follows immediately that
\[
[\widetilde H_2,\widetilde H_3]=[R_2,R_3].
\]

It remains to normal order the relative commutator.  The cancellation of the positive-order differential terms follows
from the calculation in Theorem~\ref{thm:triple-decomposition}, specialized
to \(n=k=3\).  The scalar remainder is
\[
[R_2,R_3]
=r^2(r-1)^2\mathcal F(x,y,z),
\]
where, with
\[
U(t)=b''(t),
\qquad
V(t)=b'''(t)=U'(t),
\]
one has
\[
\begin{aligned}
\mathcal F(x,y,z)={}&
V(x)(U(z)-U(y))
+V(y)(U(x)-U(z))  \\
&+V(z)(U(x)-U(y)).
\end{aligned}
\]
For \(b(t)=\log\theta(t)\),
\[
U(t)=-\wp(t)+c_\tau,
\qquad
V(t)=-\wp'(t).
\]
The constant cancels from all differences, and therefore
\[
\begin{aligned}
\mathcal F=-\{&
\wp'(x)(\wp(y)-\wp(z))
+\wp'(y)(\wp(z)-\wp(x)) \\
&+\wp'(z)(\wp(y)-\wp(x))\}.
\end{aligned}
\]
Because \(x+y-z=0\), the three points of the Weierstrass cubic associated
with \(x,y,-z\) are collinear.  The Frobenius--Stickelberger condition is
therefore most naturally written in determinant form:
\[
\det
\begin{pmatrix}
1&\wp(x)&\wp'(x)\\
1&\wp(y)&\wp'(y)\\
1&\wp(-z)&\wp'(-z)
\end{pmatrix}
=0,
\qquad x+y-z=0.
\]
Expanding this determinant, and using the parity of \(\wp\) and \(\wp'\),
gives the genus-one Fay identity
\[
\wp'(x)(\wp(y)-\wp(z))
+\wp'(y)(\wp(z)-\wp(x))
+\wp'(z)(\wp(y)-\wp(x))=0.
\]
Thus \(\mathcal F=0\), so \([R_2,R_3]=0\), completing the proof.
\end{proof}

Equivalently, with
\[
\widetilde\Omega_3(u)=\Delta\widetilde D_3(u),
\]
one has
\[
\widetilde\Omega_3(u)\Delta^{-1}\widetilde\Omega_3(v)
=
\widetilde\Omega_3(v)\Delta^{-1}\widetilde\Omega_3(u).
\]
In terms of the naive determinant,
\[
\widetilde\Omega_3(u)
=
\Omega_3(u)
-\Delta\bigl(
3r(r-1)a''u
+r(r-1)a''H_1
+r(r^2-1)a'''
\bigr).
\]
For \(A(Q)=\theta(Q-\xi)\), the functions \(a'',a'''\) are explicitly \(c_\tau-\wp(Q-\xi)\) and
\(-\wp'(Q-\xi)\), respectively.

\section{All-rank matching theorem and relative commutativity}

\subsection{Set partitions and the matching formula}

Fix a nonsingular elliptic curve,
an odd theta function \(\theta\), and \(r\in\C\).  Put \(b=\log\theta\)
on the local charts specified in Section~\ref{sec:conventions}.  All identities are
identities of differential operators with meromorphic coefficients on
simply connected theta charts in the configuration space of pairwise
distinct points.  The conjugated formulas have elliptic coefficients;
the global interpretation of the ungauged operators is stated separately
in the descent theorem.  No genericity
condition on \(r\) is required.

Let \(N=\{1,\ldots,n\}\), and work in the translation-invariant directions
with commuting derivatives
\[
\delta_i=\partial_{q_i}-\frac1n\sum_{a=1}^n\partial_{q_a},
\qquad
\sum_i\delta_i=0.
\]
Set
\[
f(q)=\sum_{i<j}b(q_i-q_j),
\qquad
\rho_i=\delta_i f,
\qquad
L_i=\delta_i+r\rho_i,
\qquad
g=r(r-1).
\]
Then
\[
[L_i,L_j]=0,
\qquad
\sum_iL_i=0.
\]
For a subset \(S\subseteq N\), write
\[
\delta_S=\prod_{i\in S}\delta_i,
\qquad
c_S=e^{-f}\delta_S(e^f).
\]
Here \(c_S\) is a multiplication coefficient; the parentheses distinguish
it from conjugation of the differential operator \(\delta_S\).
The relative coefficients furnished by the universal determinant expansion
are
\[
R_k=
\sum_{\substack{S\subseteq N\\ |S|\leq k}}
r^{|S|}c_S\,
e_{k-|S|}\bigl((\delta_i)_{i\in N\setminus S}\bigr).
\]
Put
\[
U_{ij}=b''(q_i-q_j),
\qquad
V_{ij}=b'''(q_i-q_j),
\qquad i<j.
\]
If \(M\) is a matching, let \(V(M)\) be its vertex set and
\[
U_M=\prod_{\{i,j\}\in M}U_{ij}.
\]
Here a matching means a set of pairwise vertex-disjoint unordered edges in
the complete graph on \(N\).  For a finite family of commuting operators
\((A_i)_{i\in I}\), \(e_d((A_i)_{i\in I})\) denotes its degree-\(d\) elementary
symmetric polynomial, with \(e_0=1\) and \(e_d=0\) outside
\(0\leq d\leq |I|\).

Repeated use of the product rule expresses a derivative of \(e^f\)
as a sum indexed by set partitions.  Here \(f\) is a sum of functions of
pairs of particle coordinates.  A mixed derivative involving three
distinct indices therefore vanishes.  Only singleton blocks and disjoint
pairs remain; the singleton terms are included in \(L_i\), and each pair
contributes \(-U_{ij}\).  The following theorem gives the resulting
matching formula.

\begin{theorem}[Matching formula for arbitrary rank]\label{thm:matching}
For every \(0\leq k\leq n\),
\[
R_k=
\sum_{\substack{M\text{ a matching in }N\\2|M|\leq k}}
(-g)^{|M|}U_M\,
e_{k-2|M|}\bigl((L_i)_{i\in N\setminus V(M)}\bigr).
\]
In particular, \(R_0=1\), \(R_1=0\), and
\[
R_2=e_2(L)-g\sum_{i<j}U_{ij}.
\]
\end{theorem}

\begin{proof}
For \(I\subseteq N\), define
\[
P_I=\sum_{S\subseteq I}r^{|S|}c_S\delta_{I\setminus S}.
\]
Then \(R_k=\sum_{|I|=k}P_I\).  For a nonempty block \(B\subseteq I\),
write \(f_B=\delta_Bf\).  The product-rule formula indexed by \(\Pi(S)\) gives
\[
c_S=\sum_{\pi\in\Pi(S)}\prod_{B\in\pi}f_B.
\]
Since \(f\) is a sum of functions depending on two particle coordinates,
\[
f_B=0\quad(|B|\geq3),
\qquad
f_{\{i\}}=\rho_i,
\qquad
f_{\{i,j\}}=-U_{ij},
\]
where the indices in a block are distinct.  Thus only partitions into
singletons and disjoint pairs survive.

Moreover,
\[
L_J=\prod_{i\in J}L_i=e^{-rf}\delta_Je^{rf}.
\]
In its normal expansion a partition with \(s\) singleton blocks and \(p\)
pair blocks has coefficient \(r^{s+p}\).  In \(P_I\), the same partition has
coefficient \(r^{s+2p}\).  To re-expand \(P_I\) in the \(L\)-basis, choose
\(m\) of the \(p\) pairs as explicit contractions.  Their total coefficient
is
\[
\sum_{m=0}^{p}\binom{p}{m}g^m r^{s+p-m}
=r^s(r+g)^p
=r^{s+2p},
\]
because \(r+g=r^2\).  Hence
\[
P_I=
\sum_{M\text{ a matching in }I}
g^{|M|}
\prod_{\{i,j\}\in M}f_{\{i,j\}}
L_{I\setminus V(M)}.
\]
Using \(f_{\{i,j\}}=-U_{ij}\) and summing over \(|I|=k\) proves the
formula.
\end{proof}

\subsection{Decomposition of commutators over triples of particles}\label{sec:commutator-triples}

We first fix the determinant convention used below.  Let
\[
E:\quad y^2=4x^3-g_2x-g_3,
\qquad
P(t)=\bigl(\wp(t),\wp'(t)\bigr)
\]
be a nonsingular Weierstrass cubic with its analytic uniformization.  Order
the standard pole basis at the origin as
\[
\phi_0(t)=1,
\qquad
\phi_{2a}(t)=\wp(t)^a,
\qquad
\phi_{2a+1}(t)=\wp(t)^{a-1}\wp'(t)
\quad(a\geq1).
\]
Thus the pole orders are \(0,2,3,4,5,\ldots\).  If
\((d_1,\ldots,d_m)=(0,2,3,\ldots,m)\), define the \(m\)-point
Frobenius--Stickelberger determinant by
\[
\operatorname{FS}_m(t_1,\ldots,t_m)
=\det\bigl[\phi_{d_j}(t_i)\bigr]_{i,j=1}^m.
\]
Up to a nonzero constant \(C_m\), depending only on the chosen
normalizations, the Frobenius--Stickelberger formula is
\[
\operatorname{FS}_m(t_1,\ldots,t_m)
=C_m\,
\frac{\sigma(t_1+\cdots+t_m)
      \prod_{a<b}\sigma(t_a-t_b)}
     {\prod_{a=1}^m\sigma(t_a)^m}.
\]
The normalization constant is immaterial for the zero locus.  For \(m=3\)
this reads
\[
\operatorname{FS}_3(x,y,z)
=\det
\begin{pmatrix}
1&\wp(x)&\wp'(x)\\
1&\wp(y)&\wp'(y)\\
1&\wp(z)&\wp'(z)
\end{pmatrix}.
\]
If \(x+y+z=0\) on the elliptic curve, the three points \(P(x),P(y),P(z)\)
are collinear and this determinant vanishes.  Conversely, away from the
usual coincident and torsion degeneracies, its vanishing is the collinearity
form of the elliptic addition law \cite{FrobeniusStickelberger1877}.

For \(i<j<\ell\), define the scalar Fay expression for this ordered triple of particle indices
\[
\begin{aligned}
\mathcal F_{ij\ell}={}&
V_{ij}(U_{i\ell}-U_{j\ell})
+V_{j\ell}(U_{ij}-U_{i\ell})\\
&+V_{i\ell}(U_{ij}-U_{j\ell}).
\end{aligned}
\]
For \(A\subseteq N\), denote by \(\mathcal R_s^{(A)}\) the matching
expression of Theorem~\ref{thm:matching} with all indices restricted to
\(A\).  The original operators \(L_i\) are retained; relative derivatives
are not recomputed for the smaller set.  Put \(\mathcal R_0^{(A)}=1\).

\begin{theorem}[Commutator decomposition over particle triples]\label{thm:triple-decomposition}
For \(3\leq k\leq n\),
\[
[R_2,R_k]
=g^2\sum_{i<j<\ell}
\mathcal F_{ij\ell}\,
\mathcal R_{k-3}^{(N\setminus\{i,j,\ell\})}.
\]
\end{theorem}

\begin{proof}
Since \(\sum_iL_i=0\),
\[
e_2(L)=-\frac12\sum_iL_i^2.
\]
For every multiplication operator \(h\),
\[
[e_2(L),h]
=-\sum_i(\delta_i h)L_i-\frac12\sum_i\delta_i^2h.
\]
Let \(W_{ij}=b''''(q_i-q_j)\).  If \(M\) is a matching, disjointness of
its edges gives
\[
[e_2(L),U_M]
=-\sum_{\{i,j\}\in M}
U_{M\setminus\{i,j\}}
\bigl(V_{ij}(L_i-L_j)+W_{ij}\bigr).
\]
For the multiplication coefficient \(U_{ij}\), the differential Ore
rule gives \([L_a,U_{ij}]=\delta_a(U_{ij})\).  Since
\(\delta_iU_{ij}=V_{ij}\), \(\delta_jU_{ij}=-V_{ij}\), and
\(\delta_iV_{ij}=W_{ij}\), we obtain
\[
[U_{ij},L_i+L_j]=0,\qquad
[U_{ij},L_iL_j]=V_{ij}(L_i-L_j)+W_{ij}.
\]
Also, \(L_a\) commutes with \(U_{ij}\) for \(a\notin\{i,j\}\).
If \(i,j\) are both unmatched and \(A=C\sqcup\{i,j\}\), expanding
the elementary symmetric polynomial according to whether its terms
contain \(L_i\), \(L_j\), or both therefore gives
\[
[U_{ij},e_d((L_a)_{a\in A})]
=\bigl(V_{ij}(L_i-L_j)+W_{ij}\bigr)e_{d-2}((L_a)_{a\in C}).
\]
This cancels exactly against the preceding kinetic term obtained by adding
the edge \(\{i,j\}\) to the matching.  Hence all \(W_{ij}\)-terms and all
contributions whose potential edge has two unmatched endpoints cancel.

The remaining configuration has a matched edge and one unmatched vertex.
For a fixed triple \(i<j<\ell\), the three possible choices of matched edge
give respectively
\[
U_{ij}(V_{i\ell}+V_{j\ell}),
\qquad
U_{i\ell}(V_{ij}-V_{j\ell}),
\qquad
-U_{j\ell}(V_{ij}+V_{i\ell}).
\]
Their sum is \(\mathcal F_{ij\ell}\).  A residual matching \(M\) outside
the triple carries coefficient \(g^2(-g)^{|M|}\), and the unmatched outside
vertices contribute
\[
e_{k-3-2|M|}
\bigl((L_a)_{a\in N\setminus(\{i,j,\ell\}\cup V(M))}\bigr).
\]
Summing the residual matchings gives the displayed formula.
\end{proof}

For \(b=\log\theta\),
\[
U(t)=c_\tau-\wp(t),
\qquad
V(t)=-\wp'(t).
\]
With the oriented convention \(U_{ji}=U_{ij}\), \(V_{ji}=-V_{ij}\), one
has
\[
\mathcal F_{ij\ell}
=\det
\begin{pmatrix}
1&U_{ij}&V_{ij}\\
1&U_{j\ell}&V_{j\ell}\\
1&U_{\ell i}&V_{\ell i}
\end{pmatrix}.
\]
This is the Frobenius--Stickelberger determinant for the three cyclic
arguments
\[
(q_i-q_j)+(q_j-q_\ell)+(q_\ell-q_i)=0,
\]
written after the invertible affine change of columns
\(U=c_\tau-\wp\), \(V=-\wp'\).  The corresponding points on the
Weierstrass cubic are collinear.  Thus \(\mathcal F_{ij\ell}=0\) for
each triple separately, and \([R_2,R_k]=0\) in every rank.  For four
particles the formula reads
\[
[R_2,R_4]
=g^2\sum_{\ell=1}^4\mathcal F_{\widehat\ell}L_\ell,
\]
where \(\mathcal F_{\widehat\ell}=\mathcal F_{ijk}\) for the increasing
triple \(\{i,j,k\}=N\setminus\{\ell\}\).  The fourth particle contributes
only \(L_\ell\).  All the elliptic geometry of its coefficient lies in the
other three differences.  In higher rank the operator left on the
complement is itself a sum over matchings, but the scalar Fay relation
is the same.  The triples arise in taking the commutator.  The determinant
itself still has only the pair contractions \(-r(r-1)U_{ij}\).

This argument uses ordinary genus-one Fay at the three cyclic differences.
At rank four there is already another question, whether \(R_3\) commutes
with \(R_4\).  Theorem~\ref{thm:relative-commutativity} settles this and
all higher pairs by identifying the relative operators.  The
finite-shift proof in Section~\ref{sec:ore-difference} reaches the same
result from the complementary-subset identity for every subset size.

\subsubsection{Sylvester recursion and Kleinian addition}
\label{sec:sylvester-bridge}

Buchstaber, Enolskii, and Leykin give a complementary construction in which
an addition hierarchy is generated directly by Sylvester's determinant
identity \cite{BLE1997}.  For a smooth function \(f(x,y)\) and parameters
\(\lambda,\mu\), set \(F_0=1\), \(F_1=f\), and
\[
F_{n+1}F_{n-1}
=\lambda\bigl(
F_n\partial_{xy}F_n-(\partial_xF_n)(\partial_yF_n)
\bigr)
+\mu fF_n^2.
\]
Their theorem proves that every \(F_n\) is a differential polynomial with
integral coefficients in \(f\), its derivatives, \(\lambda\), and \(\mu\),
and constructs a matrix \(M_n=(m_{ij})_{i,j=1}^n\) such that
\[
F_n=\det M_n.
\]

\begin{proposition}[Sylvester--Pl\"ucker determinant identity]\label{result:08}
Let \(A\) be a square matrix over a commutative ring, let \(\Delta=\det A\), and let
\(\Delta_i^k\) and \(\Delta_{ij}^{k\ell}\) denote the ordered minors obtained
by deleting respectively row \(i\), column \(k\), and rows \(i,j\), columns
\(k,\ell\), where \(i<j\) and \(k<\ell\).  Then
\[
\Delta\,\Delta_{ij}^{k\ell}
=\Delta_i^k\Delta_j^\ell-\Delta_i^\ell\Delta_j^k.
\]
This is a Pl\"ucker-type quadratic relation for determinants.  On any chart
where \(\Delta_i^\ell\Delta_j^k\) is invertible, its normalized form is the minor
cross-ratio identity
\[
\mathfrak C_{ij}^{k\ell}(A)
:=\frac{\Delta_i^k\Delta_j^\ell}
        {\Delta_i^\ell\Delta_j^k}
=1+\frac{\Delta\,\Delta_{ij}^{k\ell}}
         {\Delta_i^\ell\Delta_j^k}.
\]
For the adjacent BLE matrices, division of the bilinear recurrence
by \(F_n^2\), on a chart where \(F_n\ne0\), gives
\[
\frac{F_{n+1}F_{n-1}}{F_n^2}
=\lambda\,\partial_x\partial_y\log F_n+\mu f.
\]
The cross-ratio uses the product of the two off-diagonal minors as
denominator.  The logarithmic equation uses the square of \(F_n\).
\end{proposition}

\begin{proof}
The first formula is the Sylvester--Desnanot--Jacobi identity.  It has the
same three-term quadratic form as the Grassmann--Pl\"ucker relations among
minors.  Division by \(\Delta_i^\ell\Delta_j^k\) gives the normalized
formula.  For the BLE matrices, the full and complementary minors are
\(F_{n+1}\) and \(F_{n-1}\), while the four single-deletion minors form
\[
\begin{pmatrix}
F_n & \eta\,\partial_xF_n\\
\xi\,\partial_yF_n &
\lambda\,\partial_{xy}F_n+\mu fF_n
\end{pmatrix},
\qquad \eta\xi=\lambda.
\]
Consequently Sylvester's identity is exactly the defining BLE recurrence.
Dividing that recurrence by \(F_n^2\) and using
\[
\partial_x\partial_y\log F_n
=\frac{F_n\partial_{xy}F_n-(\partial_xF_n)(\partial_yF_n)}{F_n^2}
\]
proves the last formula.
\end{proof}

\begin{remark}[Toda equation for determinant quotients]\label{result:09}
Assume \(\lambda\ne0\), take \(n\geq2\), and work locally where
\(F_{n-2},F_{n-1},F_n,F_{n+1}\) are nonzero.  Choose branches of the
logarithms and put
\[
q_n=\log\frac{F_n}{F_{n-1}}.
\]
Writing the normalized Sylvester equation at \(n\) and at \(n-1\), then
subtracting, eliminates the common source \(\mu f\) and gives
\[
\partial_x\partial_y q_n
=\frac1\lambda\left(
e^{q_{n+1}-q_n}-e^{q_n-q_{n-1}}
\right).
\]

\end{remark}

In the CF construction the Cramer quotients involve cofactors.
Cross-multiplication again exposes quadratic relations among determinants,
as it did for adjacent BLE minors.  Both constructions use identities among minors, followed by normalized
determinant ratios.  Theta or sigma specialization then gives the Fay
identity.

For the normalization \(\mu=1\), the matrix entries are encoded by the
formal exponential generating function
\[
G(x,y;u,v)
=1+\sum_{i,j\geq1}m_{ij}(x,y)\frac{u^i}{i!}\frac{v^j}{j!}.
\]
If \(\eta\xi=\lambda\), it is the unique formal solution of
\[
\begin{aligned}
(\partial_v-\eta\partial_x)\partial_uG
 &=f(x,y+\xi u)G,\\
\partial_v(\partial_u-\xi\partial_y)G
 &=f(x+\eta v,y)G,
\end{aligned}
\qquad
G(x,y;0,v)=G(x,y;u,0)=1.
\]
Compatibility of this two-direction linear system is equivalent to the
existence of the matrices \(M_n\).  Thus Sylvester's finite minor identity
and compatibility of the two displayed linear equations describe the
same construction in this normalization.

For the Kleinian specialization, let \(\sigma\) be the hyperelliptic sigma
function associated with a fixed nonsingular hyperelliptic curve of genus
\(\gamma\), with coordinates \(u,v\in\C^\gamma\) on the universal
cover of its Jacobian.  We use the sigma normalization of
\cite[Section~3, formula~(3.3)]{BLE1997}.  Multiplication of \(\sigma\)
by \(c\ne0\) multiplies the addition quotient below by \(c^{-2}\)
and leaves its logarithmic second derivatives unchanged.  Put
\[
\wp_{ab}(u)=-\partial_{u_a}\partial_{u_b}\log\sigma(u).
\]
For a skew-symmetric matrix \(B\) of even size, its Pfaffian is the
alternating sum over pairings, normalized by \(\operatorname{Pf}(B)^2=\det B\)
and \(\operatorname{Pf}\begin{psmallmatrix}0&a\\-a&0\end{psmallmatrix}=a\).
BLE construct skew matrices \(\mathcal M_k(u,v)\) from differences of
Kleinian \(\wp\)-functions and denote their Pfaffians here by
\(\mathfrak S_k(u,v)\).  With
\[
\mathfrak S_0=1,
\qquad
\mathfrak S_1(u,v)=\wp_{\gamma\gamma}(v)
                   -\wp_{\gamma\gamma}(u),
\]
the Pfaffians satisfy
\[
4\mathfrak S_{k+1}\mathfrak S_{k-1}
=\left[
\left(\partial_{u_\gamma}^2-\partial_{v_\gamma}^2\right)
\log\mathfrak S_k+2\mathfrak S_1
\right]\mathfrak S_k^2.
\]
Equivalently,
\[
\mathfrak S_k(u,v)
=\mathcal D_k^{\rm Syl}\left(
\wp_{\gamma\gamma}(v)-\wp_{\gamma\gamma}(u);
\frac14,\frac12
\right).
\]
Here \(\mathcal D_k^{\rm Syl}(f;\lambda,\mu)\) denotes the differential
polynomial \(F_k\) generated by the Sylvester recursion above, using
\(x=(u_\gamma+v_\gamma)/2\), \(y=(u_\gamma-v_\gamma)/2\), and
holding the other coordinates fixed.  Then
\(\partial_x\partial_y=\partial_{u_\gamma}^2-\partial_{v_\gamma}^2\).
At the index \(k=\gamma\), this gives the algebraic sigma addition
theorem
\[
\frac{\sigma(u+v)\sigma(u-v)}
     {\sigma(u)^2\sigma(v)^2}
=\mathfrak S_\gamma(u,v).
\]

The same polynomial also detects three-point addition.  For
\(i=1,\ldots,\gamma\), the following two families of bilinear differential
relations hold if \(u+v+w=0\) modulo the period lattice.  The converse
requires additional nondegeneracy hypotheses and is not asserted here:
\[
\begin{aligned}
\mathfrak S_\gamma(v,w)
(\partial_{u_i}+\partial_{v_i})\mathfrak S_\gamma(u,v)
&=\mathfrak S_\gamma(u,v)
(\partial_{v_i}+\partial_{w_i})\mathfrak S_\gamma(v,w),\\
\mathfrak S_\gamma(w,u)
(\partial_{u_i}+\partial_{v_i})\mathfrak S_\gamma(u,v)
&=\mathfrak S_\gamma(u,v)
(\partial_{w_i}+\partial_{u_i})\mathfrak S_\gamma(w,u).
\end{aligned}
\]
Indeed, put \(\zeta_i=\partial_{u_i}\log\sigma\).  Logarithmic
differentiation of the addition quotient gives
\[
(\partial_{u_i}+\partial_{v_i})\log\mathfrak S_\gamma(u,v)
=2\bigl(\zeta_i(u+v)-\zeta_i(u)-\zeta_i(v)\bigr).
\]
If \(u+v+w\) is a period, oddness of \(\zeta_i\) and its constant
increment under that period make the right-hand side invariant under
cyclic permutation of \(u,v,w\).  Multiplying by the two Pfaffians
and continuing meromorphically gives the displayed bilinear identities.
In genus one, \(\mathfrak S_1(u,v)=\wp(v)-\wp(u)\), and these relations
reduce, where the displayed denominators are nonzero, to
\[
\frac{\wp'(u)-\wp'(v)}{\wp(u)-\wp(v)}
=
\frac{\wp'(w)-\wp'(u)}{\wp(w)-\wp(u)},
\qquad u+v+w=0.
\]
This is exactly the equality of secant slopes for three collinear points on
the Weierstrass cubic, hence \(\operatorname{FS}_3(u,v,w)=0\).  The BLE
construction therefore supplies the chain
\[
\begin{gathered}
\text{Sylvester minors}
\longrightarrow
\text{determinant/Pfaffian recursion}\\
\longrightarrow
\text{sigma addition}
\longrightarrow
\text{genus-one Frobenius--Stickelberger/Fay identity}.
\end{gathered}
\]

\subsection{Sekiguchi operators and the elliptic Dunkl construction}

The Ochiai--Oshima--Sekiguchi formula identifies each matching coefficient
with a member of a known commuting family, including the pairs that do
not involve \(R_2\).  In type \(A_{n-1}\),
the roots are the differences \(e_i-e_j\) of standard coordinate vectors.
Three distinct particle indices determine a subsystem of type \(A_2\),
which has root-system rank two.  Thus root-system rank two and particle
number three refer to the same subsystem.

\begin{theorem}[Complete all-rank relative commutativity]\label{thm:relative-commutativity}
For \(b=\log\theta\),
\[
[R_j,R_k]=0,
\qquad 0\leq j,k\leq n.
\]
\end{theorem}

\begin{proof}
Conjugate by \(e^{rf}\).  Since
\[
e^{rf}L_ie^{-rf}=\delta_i,
\]
Theorem~\ref{thm:matching} becomes
\[
\widehat R_k:=e^{rf}R_ke^{-rf}
=\sum_M(-g)^{|M|}U_M\,
e_{k-2|M|}\bigl((\delta_i)_{i\in N\setminus V(M)}\bigr).
\]
Because \(U(t)=c_\tau-\wp(t)\), put
\[
\mathsf u(t)=-gU(t)=g\bigl(\wp(t)-c_\tau\bigr).
\]
For \(n\geq3\), the potential \(\mathsf u(t)=g\wp(t)-g c_\tau\)
has the form \(C_1\wp(t)+C_2\) in \cite[Theorem~1]{OOS1994}.
Ochiai--Oshima--Sekiguchi give the commuting \(A_{n-1}\) operators
\cite[Theorem~2(iii)]{OOS1994} in the explicit form
\[
\begin{aligned}
P_k={}&
\sum_{m=0}^{\lfloor k/2\rfloor}
\frac{1}{2^m m!(k-2m)!}
\sum_{\sigma\in S_n}
\sigma\bigl(
\mathsf u(q_1-q_2)\cdots \mathsf u(q_{2m-1}-q_{2m})\\
&\hspace{42mm}\cdot
\partial_{2m+1}\cdots\partial_k
\bigr).
\end{aligned}
\]
Each fixed matching and derivative set occurs
\(2^m m!(k-2m)!(n-k)!\) times.  Consequently, on
translation-invariant functions,
\[
P_k=(n-k)!\,\widehat R_k.
\]
On this subspace \(\partial_i=\delta_i\), and each \(P_k\) preserves
the subspace because its coefficients depend only on differences.
The equality \([P_j,P_k]=0\) therefore gives
\([\widehat R_j,\widehat R_k]=0\) on all functions of the relative
variables.  In coordinates consisting of \(Q\) and \(n-1\) differences,
the \(\widehat R_k\) differentiate only the differences and have
\(Q\)-independent coefficients.  The identity thus holds on each
\(Q\)-slice of an arbitrary local test function.  Conjugating back
gives the assertion for \(n\geq3\).  For \(n=2\) we have \(R_0=1\)
and \(R_1=0\), so the assertion follows at once.
\end{proof}

Section~\ref{sec:ore-difference} gives a second proof, by taking the
differential limit of the commuting difference polynomials.

The Fay identity also proves commutativity of the associated elliptic
Dunkl operators.  Buchstaber--Felder--Veselov construct the
\(A_{n-1}\) elliptic Dunkl operators
\[
\sigma_\lambda(x)
=\frac{\theta'(0)\theta(x-\lambda)}
       {\theta(x)\theta(-\lambda)},
\qquad
\nabla_i^\lambda
=\partial_i
+\kappa\sum_{j\ne i}
\sigma_{\lambda_i-\lambda_j}(q_i-q_j)s_{ij}.
\]
Here \(s_{ij}\) acts on a function by interchanging \(q_i\) and \(q_j\);
the auxiliary parameters \(\lambda=(\lambda_1,\ldots,\lambda_n)\) are
held fixed.  Their differences satisfy
\(\lambda_i-\lambda_j\notin\Lambda\) before taking a regularized limit.
The constant \(\kappa\in\C\) is the Dunkl coupling; this paragraph
describes the construction and does not fix a normalization identifying
its generators with the \(R_k\).  The theta quotient \(\sigma_\lambda\) is the Kronecker
kernel in the convention used here.
Their commutator calculation reduces, for \(A_{n-1}\), to rank-two root
subsystems: \(A_1\times A_1\) is automatic, while \(A_2\) is exactly the
Kronecker/Fay functional equation \cite{BFV1994}.  The regular
zero-dynamical-parameter construction of
Etingof--Felder--Ma--Veselov then produces the commuting quantum elliptic
Calogero--Moser operators \cite{EFMV2011}.  This construction gives commuting operators for the same type-\(A\)
Calogero--Moser problem.  A coefficient-by-coefficient comparison requires
a choice of coupling and normalization; the proof of the present
commutativity theorem uses the explicit OOS identification above.

\section{Correction terms for the coordinate sum}\label{sec:q-correction}

We now combine the relative commuting family with differentiation in
\(Q\), keeping all relative differences fixed.  Write the Frobenius
determinant and define the corresponding operator by
\[
\Delta=A(Q)e^f,
\qquad
a(Q)=\log A(Q),
\qquad
\mathcal D_Q=\partial_Q+ra'(Q).
\]
The raw determinant has the universal subset expansion
\[
D_n(u)=
\sum_{S\subseteq N}r^{|S|}
c_S^\Delta\prod_{i\notin S}(\partial_i+u),
\qquad
c_S^\Delta=\Delta^{-1}(\partial_S\Delta).
\]
Its product-rule expansion indexed by set partitions is
\[
c_S^\Delta
=\sum_{\pi\in\Pi(S)}
  \prod_{B\in\pi}\bigl(a^{(|B|)}+f_B\bigr),
\qquad f_B=\delta_Bf.
\]
After distributing each parenthesis, a partition block \(B\) contributes
either the derivative \(a^{(|B|)}(Q)\) or the relative derivative \(f_B\).
The prefactor \(r^{|S|}\) assigns the weight \(r^{|B|}\) to either
contribution.  Define the correction operation \(\mathfrak N_Q\) on
this labeled set-partition expansion by replacing the contribution from
\(a(Q)\) as follows:
\[
r^{|B|}a^{(|B|)}\longmapsto r\,a^{(|B|)}
\qquad (|B|\geq2),
\]
leaving the terms involving \(a'(Q)\) and every relative derivative
\(f_B\) unchanged.  Thus
\(\mathfrak N_Q\) removes precisely the excess weight
\((r^{|B|}-r)a^{(|B|)}\); it does not discard the derivatives of \(a\)
that are forced by normal ordering powers of \(\mathcal D_Q\).

\begin{theorem}[Correction formula for arbitrary rank]\label{thm:q-correction}
The corrected determinant is
\[
\mathfrak N_QD_n(u)=\widetilde D_n(u)
=\sum_{k=0}^n
R_k\,(u+\mathcal D_Q)^{n-k}.
\]
\end{theorem}

\begin{proof}
Introduce independent increments \(t=(t_1,\ldots,t_n)\) and put
\(T=\sum_i t_i\).  On a local test function \(H\), the subset expansion
above says that \(D_n(u)H\) is the coefficient of \(t_1\cdots t_n\) in
\[
e^{uT}\,\frac{A(Q+rT)}{A(Q)}\,
e^{f(q+rt)-f(q)}H(q+t).
\]
Indeed, the indices differentiating \(\Delta(q+rt)\) give the subset
\(S\) and its weight \(r^{|S|}\).  In the logarithm of the \(A\)-quotient,
the coefficient of \(\prod_{i\in B}t_i\) for a nonempty set \(B\) is
\(r^{|B|}a^{(|B|)}(Q)\).  Replacing that quotient by
\[
\exp\{r(a(Q+T)-a(Q))\}
=\left(\frac{A(Q+T)}{A(Q)}\right)^r
\]
changes this coefficient to \(r a^{(|B|)}(Q)\).  Exponentiating
sums over all partitions of the differentiated indices, including
partitions with several nonsingleton blocks.  Terms containing any
\(t_i^2\) cannot contribute to \(t_1\cdots t_n\).

The replacement has the same effect as applying the row expansion
with \(\Delta=e^f\) to \(A(Q)^rH\), then multiplying by \(A(Q)^{-r}\).
For \(\Delta=e^f\), splitting each \(\partial_i=\partial_Q+\delta_i\)
and collecting the choices of \(\delta_i\) in the subset expansion
gives \(\sum_k R_k(u+\partial_Q)^{n-k}\) by the definition of \(R_k\).
Since \(A(Q)\) commutes with every relative operator, this conjugation
replaces \(\partial_Q\) by \(\mathcal D_Q\) and proves the formula.
\end{proof}

In ranks two and three this operation gives exactly the correction
terms displayed above.  In rank four it reads explicitly
\[
\widetilde D_4(u)
=(u+\mathcal D_Q)^4
+R_2(u+\mathcal D_Q)^2
+R_3(u+\mathcal D_Q)+R_4,
\]
because \(R_1=0\).

Since \([\mathcal D_Q,R_k]=0\) and the \(R_k\) commute pairwise,
\[
[\widetilde D_n(u),\widetilde D_n(v)]=0
\qquad\text{for all }u,v.
\]
\section{Exact local elliptic Cramer--Capelli identity}

Which entries of the interpolation matrix give the weight of a matched
pair?  Let \(X=X^{\rm ell}\) be the theta evaluation matrix and put
\[
C=X'X^{-1},
\qquad
P=\operatorname{diag}(\partial_1,\ldots,\partial_n),
\qquad
\mathcal K=P+(r-1)C.
\]
For \(S\subseteq N\), let \(C_{S,S}\) denote the corresponding principal
submatrix.  Define the normally ordered determinant
\[
\Ndet_C(uI+P+rC)
:=
\sum_{S\subseteq N}
r^{|S|}\det C_{S,S}
\prod_{i\notin S}(\partial_i+u),
\]
where every multiplication coefficient is placed to the left of the
commuting derivatives, and \(\det C_{\varnothing,\varnothing}=1\).

\begin{theorem}[Universal local Cramer--Capelli identity]\label{result:13}
On every chart on which \(X\) is invertible,
\[
\Delta^{-1}\rdet M^{\rm ell}(u)
=
\Ndet_C(uI+\mathcal K+C)
=
\Ndet_C(uI+P+rC).
\]
Thus the determinant formula changes the coefficient of \(C\) from
\(r-1\) to \(r\):
\[
\mathcal K=P+(r-1)C
\quad\longmapsto\quad
\mathcal K+C=P+rC.
\]
\end{theorem}

\begin{proof}
Let \(X^{(S)}\) be obtained from \(X\) by differentiating precisely the
rows indexed by \(S\).  Since \(X'=CX\), one has
\[
X^{(S)}=B_SX,
\]
where row \(i\) of \(B_S\) is row \(i\) of \(C\) for \(i\in S\), and is
the \(i\)-th coordinate row otherwise.  Laplace expansion along the
unchanged coordinate rows gives
\[
\frac{\partial_S\Delta}{\Delta}
=\frac{\det X^{(S)}}{\det X}
=\det C_{S,S}.
\]
On the other hand, separated-row multilinearity of the determinant of
\(T_{s_a}^{(i)}(u)\) gives
\[
\Delta^{-1}\rdet M^{\rm ell}(u)
=
\sum_{S\subseteq N}
r^{|S|}\frac{\partial_S\Delta}{\Delta}
\prod_{i\notin S}(\partial_i+u).
\]
Substitution proves the identity.  The equality
\(\mathcal K+C=P+rC\) is the exact theta-Cramer factorization proved
earlier.
\end{proof}

The preceding identity is the uncorrected Capelli formula.  The
formula corrected for the dependence on \(Q\) has a particularly simple
matching form.  Assume
\[
\Delta=A(Q)\prod_{i<j}\theta(q_i-q_j),
\qquad
a=\log A,
\qquad
b=\log\theta,
\]
and set
\[
c_i=C_{ii},
\qquad
U_{ij}=b''(q_i-q_j),
\qquad
g=r(r-1).
\]

\begin{lemma}[Cramer contraction identity]\label{result:14}
For \(i\ne j\),
\[
C_{ii}=\partial_i\log\Delta,
\qquad
\partial_jC_{ii}=-C_{ij}C_{ji},
\qquad
C_{ij}C_{ji}+a''(Q)=U_{ij}.
\]
\end{lemma}

\begin{proof}
The first identity follows either from Cramer's rule or from differentiating
the determinant in row \(i\).  Let \(E_j\) be the diagonal matrix with one
nonzero entry in position \(j\).  Rowwise dependence gives
\[
\partial_jX=E_jX'=E_jCX.
\]
Differentiate \(C=X'X^{-1}\).  For \(i\ne j\), the matrix
\((\partial_jX')X^{-1}\) has only row \(j\) nonzero, while
\(\partial_jX^{-1}=-X^{-1}E_jC\).  Hence
\[
\partial_jC_{ii}=-(CE_jC)_{ii}=-C_{ij}C_{ji}.
\]
The Frobenius factorization of \(\Delta\) also gives
\[
\partial_jC_{ii}
=\partial_j\partial_i\log\Delta
=a''(Q)-U_{ij}.
\]
Comparison proves the last identity.
\end{proof}

Define the covariant diagonal entries and pair contractions
\[
\Lambda_i=(\mathcal K+C)_{ii}=\partial_i+rC_{ii},
\]
\[
\begin{aligned}
W_{ij}^{\rm Cap}
&=-(\mathcal K+C)_{ij}\mathcal K_{ji}-g\,a''(Q)\\
&=-g\bigl(C_{ij}C_{ji}+a''(Q)\bigr)
=-gU_{ij}.
\end{aligned}
\]
The factors \((\mathcal K+C)_{ij}\) and \(\mathcal K_{ji}\) are
\(rC_{ij}\) and \((r-1)C_{ji}\), respectively.  Their product therefore
has coefficient \(r(r-1)\).

\begin{theorem}[Corrected elliptic matching--Capelli identity]\label{thm:matching-capelli}
For every rank,
\[
\widetilde D_n(u)
=
\ECap_{r,C}(uI+\mathcal K)
:=
\sum_{M\text{ a matching in }N}
\left(\prod_{\{i,j\}\in M}W_{ij}^{\rm Cap}\right)
\prod_{k\notin V(M)}(u+\Lambda_k).
\]
In each summand the multiplication coefficients may be written first; the
unmatched covariant derivatives do not differentiate the disjoint edge
weights.  This is an exact local elliptic Capelli identity, not merely a
commutativity statement.
\end{theorem}

\begin{proof}
The Frobenius factorization gives
\[
\Lambda_i
=\partial_i+r\partial_i\log\Delta
=\mathcal D_Q+L_i.
\]
Insert the all-rank matching formula for \(R_k\) into
\[
\widetilde D_n(u)
=\sum_{k=0}^nR_k(u+\mathcal D_Q)^{n-k}
\]
and sum the elementary-symmetric generating polynomial on the unmatched
vertices.  This gives
\[
\widetilde D_n(u)
=\sum_M(-g)^{|M|}U_M
\prod_{k\notin V(M)}(u+\mathcal D_Q+L_k).
\]
The Cramer contraction lemma identifies each factor \(-gU_{ij}\) with
\(W_{ij}^{\rm Cap}\), proving the formula.
\end{proof}

The off-diagonal Cramer entries can also be computed individually.
In the standard Frobenius normalization write
\[
\Delta=C_0\theta(z)\prod_{i<j}\theta(q_i-q_j),
\qquad
z=Q-\xi,
\]
and put
\[
\gamma_i=\prod_{k\ne i}\theta(q_i-q_k),
\qquad
\PhiK(z,q)=
\frac{\theta'(0)\theta(z+q)}{\theta(z)\theta(q)}.
\]
Replace the \(j\)-th evaluation point by \(t\) and divide the resulting
determinant by \(\Delta\).  The Frobenius product gives the cardinal section
\[
\ell_j(t)=\frac{\theta(z+t-q_j)}{\theta(z)}
           \prod_{k\ne j}\frac{\theta(t-q_k)}{\theta(q_j-q_k)}.
\]
This is the equal-configuration case of Vakulenko's inverse-intertwiner
formula~\cite[Eq.~(8)]{Vakulenko1999}. With his spectral parameter
\(z_{\rm V}=-z\), the replacement \(q_i\mapsto t\) in the evaluation
row corresponds to the spectral displacement \(-n(t-q_i)\) in that
formula. Since \(\ell_j(q_i)=\delta_{ij}\), the identity
\(C=X'X^{-1}\) gives \(C_{ij}=\ell_j'(q_i)\).  At \(i\ne j\) only the derivative of the vanishing
factor \(\theta(t-q_i)\) contributes.  This gives
\[
C_{ij}=\frac{\gamma_i}{\gamma_j}\PhiK(z,q_i-q_j),
\qquad i\ne j.
\]
For \(G=\operatorname{diag}(\gamma_1,\ldots,\gamma_n)\) this reads
\[
(G^{-1}CG)_{ij}=\PhiK(z,q_i-q_j),
\qquad i\ne j.
\]
The two entries of an oppositely oriented pair have reciprocal gauge
factors.  Their product is therefore
\[
C_{ij}C_{ji}
=\PhiK(z,q_i-q_j)\PhiK(z,q_j-q_i)
=\wp(z)-\wp(q_i-q_j).
\]
The same \(\wp(z)\) occurs in the coordinate-sum term.  In our
normalization \(b''(q)=c_\tau-\wp(q)\), and hence
\[
a''(Q)=c_\tau-\wp(z),
\]
so the spectral term cancels in the Capelli contraction,
\[
C_{ij}C_{ji}+a''(Q)
=c_\tau-\wp(q_i-q_j)=U_{ij}.
\]
\Needspace{10\baselineskip}
\section{The fixed spectral parameter and elliptic descent}\label{sec:fixed-descent}

In the local Cramer matrix, \(z=Q-\xi\) varies with \(Q\) when the
Picard parameter \(\xi\) is fixed.  Yet the contraction just computed
depends only on \(q_i-q_j\).  We can therefore realize every pair
weight on a single fixed-sum configuration space.  To do so, prescribe
an external \(z\) with \(\theta(z)\ne0\), and keep the evaluation points
pairwise distinct on \(E_\tau\).  Choose the theta basis with Picard
parameter zero, so that \(A(Y)=C_0\theta(Y)\).  On the universal cover put
\[
y_i=q_i-\frac{Q-z}{n},
\qquad
Y=\sum_i y_i=z.
\]
Then \(y_i-y_j=q_i-q_j\).  Take the theta evaluation matrix in the
independent variables \(y_i\) before restricting to \(Y=z\), and let
\(C^z\) be its Cramer matrix restricted to that hyperplane.  Define
\(\overline C^{\,z}\) by
\[
\overline C^{\,z}_{ij}=C^z_{ij}\quad(i\ne j),
\qquad
\overline C^{\,z}_{ii}=C^z_{ii}-a'(z)=\rho_i.
\]
Let \(p\) be a formal variable commuting with every relative coefficient
and derivative; it represents differentiation in \(Q\).  Put
\[
\mathcal K^z(p)
=pI+\operatorname{diag}(\delta_1,\ldots,\delta_n)
+(r-1)\overline C^{\,z}.
\]

\begin{theorem}[Fixed-spectral elliptic Capelli identity]\label{thm:fixed-spectral}
For \(\theta(z)\ne0\),
\[
\begin{aligned}
\ECap_{r,z}\bigl(uI+\mathcal K^z(p)\bigr)
&:=\sum_{M}
\prod_{\{i,j\}\in M}
\left[-(\mathcal K^z+\overline C^{\,z})_{ij}
\mathcal K^z_{ji}-g\,a''(z)\right]\\
&\hspace{19mm}\cdot
\prod_{k\notin V(M)}
\left[u+(\mathcal K^z+\overline C^{\,z})_{kk}\right]\\
&=\sum_{k=0}^nR_k(u+p)^{n-k}.
\end{aligned}
\]
Consequently its coefficients commute.  Under the substitution
\(p=\mathcal D_Q\), this is the corrected operator
\(\widetilde D_n(u)\) in the original Frobenius frame.
\end{theorem}

\begin{proof}
The tangent derivatives to \(Y=z\) are precisely
\[
\delta_i=\partial_{y_i}-\frac1n\sum_a\partial_{y_a}.
\]
Moreover,
\[
(\mathcal K^z+\overline C^{\,z})_{kk}=p+\delta_k+r\rho_k=p+L_k.
\]
For \(i\ne j\), the off-diagonal entries are unchanged by passing from
\(C^z\) to \(\overline C^{\,z}\), so the Cramer contraction identity at
\(Y=z\) gives
\[
-(\mathcal K^z+\overline C^{\,z})_{ij}\mathcal K^z_{ji}
-g\,a''(z)
=-g\bigl(C^z_{ij}C^z_{ji}+a''(z)\bigr)
=-gU_{ij}.
\]
The displayed matching polynomial is therefore
\[
\sum_M(-g)^{|M|}U_M
\prod_{k\notin V(M)}(u+p+L_k),
\]
which is the generating form of Theorem~\ref{thm:matching}.  Its
coefficients are independent of \(z\).  Thus the normalized matching
polynomial extends to \(\theta(z)=0\), where the evaluation matrix
itself is singular.
\end{proof}

Geometrically, if \(\xi=Q-z\) is the Picard parameter, the vector fields
\[
\partial_{q_i}+\partial_\xi
\]
keep \(z=Q-\xi\) fixed.  Their relative parts are the \(\delta_i\), while
their average is \(\partial_Q+\partial_\xi\), which differentiates
in \(Q\) while preserving \(z=Q-\xi\).  Thus the change from
the Frobenius frame to \(y_i\) describes differentiation tangent to
\(z=Q-\xi=\mathrm{constant}\); the coordinates \(y_i\) have fixed sum \(z\).

\begin{theorem}[Elliptic descent and corrected CF exchange]\label{result:17}
Let
\[
f=\sum_{i<j}\log\theta(q_i-q_j).
\]
The fixed-spectral Capelli operator satisfies
\[
\begin{aligned}
e^{rf}\,
\ECap_{r,z}\bigl(uI+\mathcal K^z(p)\bigr)e^{-rf}
={}&
\sum_{M\text{ a matching}}
(-g)^{|M|}U_M
\prod_{k\notin V(M)}(u+p+\delta_k).
\end{aligned}
\]
The right-hand side is a global meromorphic differential operator on the
fixed-sum configuration space of the elliptic curve.  Consequently the
ungauged Capelli operators can be glued whenever compatible transition
factors for \(e^{rf}\) have been specified.  Precisely, if local branches
\(h_\alpha=e^{rf_\alpha}\) have ratios
\(t_{\alpha\beta}=h_\alpha^{-1}h_\beta\) satisfying the cocycle condition,
local sections with \(s_\alpha=t_{\alpha\beta}s_\beta\) form the module
on which the local operators act.  For nonintegral \(r\), this choice
of transition data is an additional hypothesis.

On the chart where \(\Delta_z\ne0\), set
\[
\Delta_z=C_0\theta(z)\prod_{i<j}\theta(q_i-q_j),
\qquad
\widetilde\Omega_{n,z}(u)
=\Delta_z\,
\ECap_{r,z}\bigl(uI+\mathcal K^z(p)\bigr).
\]
Then
\[
\widetilde\Omega_{n,z}(u)\Delta_z^{-1}
\widetilde\Omega_{n,z}(v)
=
\widetilde\Omega_{n,z}(v)\Delta_z^{-1}
\widetilde\Omega_{n,z}(u).
\]
Thus the corrected fixed-spectral elliptic CF--Capelli theorem holds in
every rank.
\end{theorem}

\begin{proof}
Since \(L_i=e^{-rf}\delta_i e^{rf}\) and \(p\) commutes with the relative
variables, conjugation of the fixed-spectral matching formula replaces every
\(L_i\) by \(\delta_i\) and leaves every \(U_{ij}\) unchanged.  Now
\[
U_{ij}=c_\tau-\wp(q_i-q_j)
\]
is elliptic, and the \(\delta_i\) are global translation-invariant vector
fields.  This proves that the conjugated expression is global.  For the ungauged
form, write \(D_\alpha=h_\alpha^{-1}\widehat D h_\alpha\).  On overlaps,
\(D_\alpha=t_{\alpha\beta}D_\beta t_{\alpha\beta}^{-1}\), so the
operators act on the module with the transition data specified above.

The fixed-spectral theorem identifies the Capelli polynomial with
\(\sum_kR_k(u+p)^{n-k}\), whose coefficients commute.  Hence its values at
\(u\) and \(v\) commute.  Multiplication on the left by \(\Delta_z\) gives
the displayed CF-ordered identity.
\end{proof}

\section{Elliptic Ruijsenaars difference--Capelli theorem}\label{sec:ore-difference}

The differential correction changes the coefficient of each higher
logarithmic derivative of \(A(Q)\).  At finite step one can see all these
derivatives in a single quotient.  A shift of \(a\) selected evaluation
points by \(r\eta\) changes the argument of \(A\) from \(Q\) to
\(Q+r\eta a\).  The remaining theta factors depend only on pairs with
exactly one shifted endpoint.  They are the coefficients of the
Ruijsenaars operators \cite{Ruijsenaars1987,Hasegawa1995}.  Let
\(\eta\in\C\) be the step size, and let \(\mathsf T_i\) shift only the
\(i\)-th particle:
\[
(\mathsf T_iF)(q_1,\ldots,q_n)
=F(q_1,\ldots,q_i+\eta,\ldots,q_n).
\]
On the meromorphic coefficient field \(\mathcal F\) of
Section~\ref{sec:ore}, define the translation automorphism
\(\varsigma_i(a)(q)=a(q+\eta e_i)\), where \(e_i\) is the \(i\)-th
coordinate vector.  This field is stable under translations.  The
difference operators satisfy the Ore relations
\begin{equation}\label{eq:ore-shift-rule}
\mathsf T_i\circ a=\varsigma_i(a)\mathsf T_i,
\qquad \mathsf T_i\mathsf T_j=\mathsf T_j\mathsf T_i.
\end{equation}
Thus the formal difference algebra is the iterated extension
\(\mathcal F[\mathsf T_1;\varsigma_1,0]\cdots
[\mathsf T_n;\varsigma_n,0]\), with commuting shift symbols.
In multiplicative coordinates \(X_i=e^{2\pi iq_i}\), the same
automorphism sends \(X_i\) to \(qX_i\), with
\(q=e^{2\pi i\eta}\), and fixes the other coordinates.
For \(\alpha\in\C\), put
\[
(X_\alpha)_{ia}=s_a(q_i+\alpha\eta),
\qquad
\mathsf T=\operatorname{diag}(\mathsf T_1,\ldots,\mathsf T_n).
\]
Define the finite Cramer matrix
\[
\mathcal L_{r,\eta}
=(\mathsf T X_{r-1})X^{-1}.
\]
Here products are products of matrices of difference operators, with the
displayed order.

\begin{proposition}[Exact difference-Cramer factorization]\label{result:18}
The matrix
\[
M_{r,\eta}(\lambda)_{ia}
=s_a(q_i+r\eta)\mathsf T_i-\lambda s_a(q_i)
\]
satisfies
\[
M_{r,\eta}(\lambda)
=(\mathcal L_{r,\eta}-\lambda I)X.
\]
Moreover, as \(\eta\to0\),
\[
\mathcal L_{r,\eta}=I+\eta\mathcal K+O(\eta^2),
\]
and, for \(\lambda=1-\eta u\),
\[
\eta^{-1}M_{r,\eta}(1-\eta u)
\longrightarrow M^{\rm ell}(u).
\]
\end{proposition}

\begin{proof}
Since
\[
\mathsf T_i\circ s_a(q_i+(r-1)\eta)
=s_a(q_i+r\eta)\mathsf T_i,
\]
one has \(\mathsf T X_{r-1}=M_{r,\eta}(0)\), and the factorization follows
by multiplication on the right by \(X^{-1}X\).  Taylor expansion of each
entry gives
\[
s_a(q_i+r\eta)\mathsf T_i
=s_a(q_i)
+\eta\bigl(s_a(q_i)\partial_i+rs_a'(q_i)\bigr)
+O(\eta^2),
\]
which proves both limits.
\end{proof}

To expand the difference determinant by its shifted rows, introduce
\[
\Omega_{r,\eta}(\lambda)=\rdet M_{r,\eta}(\lambda),
\qquad
D_{r,\eta}(\lambda)=\Delta^{-1}\Omega_{r,\eta}(\lambda).
\]

\paragraph{Classical intertwining matrices and the KS determinant.}
Substituting commuting scalars \(t_i\) for the shifts in the
separated-row expression gives the characteristic determinant
\[
\det\bigl(X^{-1}\operatorname{diag}(t_i)X_r-\lambda I\bigr).
\]
Indeed, the resulting scalar matrix is
\(\operatorname{diag}(t_i)X_r-\lambda X\) and its determinant is
divided by \(\det X\). This is the classical two-intertwiner
factorization of Vakulenko~\cite[Section~2, Eq.~(27)]{Vakulenko1999}:
at fixed \(q_i\), the change from \(X\) to \(X_r\) is the displacement
\(-nr\eta\) in \(z_{\rm V}\).

For the difference operators, choose the uncentered intertwining
basis of Grekov--Zotov~\cite[Eqs.~(2.32)--(2.34)]{GrekovZotov2021}
with the Picard parameter fixed. At zero momentum nome their
normally ordered sum over shift indices \(m\in\mathbb Z\) retains
only \(m=0,1\), since the accompanying weight is
\(\omega^{m(m-1)/2}\). Identify the displacement of the section
with \(r\eta\) and the operator shift with \(\mathsf T_i\).
If \(\mu\) denotes their spectral variable in the shift series,
the particle column then has entries
\(s_a(q_i)-\mu s_a(q_i+r\eta)\mathsf T_i\).
Distinct particle columns commute entrywise. Transposition,
\(\mu=\lambda^{-1}\), and multiplication of each row by \(-\lambda\)
give \(M_{r,\eta}(\lambda)\). Division by the scalar evaluation
determinant yields \(D_{r,\eta}\), including the coordinate-sum
quotient. The correction below removes that quotient.

For a subset \(I\subseteq N\), the product shift and its theta crossing
weight will be denoted by
\[
\mathsf T_I=\prod_{i\in I}\mathsf T_i,
\qquad
V_I^{(r,\eta)}
=\prod_{\substack{i\in I\\j\notin I}}
\frac{\theta(q_i-q_j+r\eta)}{\theta(q_i-q_j)}.
\]

\begin{theorem}[Correction for finite shifts]\label{result:19}
If
\[
\Delta=A(Q)\prod_{i<j}\theta(q_i-q_j),
\]
then
\[
D_{r,\eta}(\lambda)
=\sum_{I\subseteq N}
(-\lambda)^{n-|I|}
\frac{A(Q+r\eta|I|)}{A(Q)}
V_I^{(r,\eta)}\mathsf T_I.
\]
The corrected difference-Capelli polynomial is obtained by deleting this
finite factor depending on \(Q\):
\[
\widetilde D_{r,\eta}(\lambda)
:=
\sum_{a=0}^n(-\lambda)^{n-a}H_a^{(r,\eta)},
\]
where
\[
H_a^{(r,\eta)}
=\sum_{\substack{I\subseteq N\\|I|=a}}
V_I^{(r,\eta)}\mathsf T_I.
\]
Equivalently, if \(\Omega_a\) is the coefficient of
\((-\lambda)^{n-a}\) in \(\Omega_{r,\eta}\), then
\[
\widetilde D_{r,\eta}(\lambda)
=\Delta^{-1}
\sum_{a=0}^n(-\lambda)^{n-a}
\frac{A(Q)}{A(Q+r\eta a)}\Omega_a.
\]
\end{theorem}

\begin{proof}
Separated-row multilinearity gives
\[
D_{r,\eta}(\lambda)
=\sum_{I\subseteq N}(-\lambda)^{n-|I|}
\frac{\Delta(q+r\eta\mathbf1_I)}{\Delta(q)}\mathsf T_I.
\]
In the Frobenius product, a pair with both endpoints in \(I\), or both
outside \(I\), is unchanged.  Every crossing pair contributes
\[
\frac{\theta(q_i-q_j+r\eta)}{\theta(q_i-q_j)},
\qquad i\in I,\quad j\notin I,
\]
while the factor depending on \(Q\) contributes
\(A(Q+r\eta|I|)/A(Q)\).  This proves both formulas.
\end{proof}

The \(H_a^{(r,\eta)}\) are the elliptic Ruijsenaars operators
\cite{Ruijsenaars1987,Hasegawa1995}. We give the subset-sum proof
in our normalization to obtain the corresponding difference CF
relation.

\begin{theorem}[Ruijsenaars commutativity and difference CF relation]\label{thm:difference-commutativity}
For all \(0\leq a,b\leq n\),
\[
[H_a^{(r,\eta)},H_b^{(r,\eta)}]=0.
\]
Consequently
\[
[\widetilde D_{r,\eta}(\lambda),
  \widetilde D_{r,\eta}(\mu)]=0.
\]
With
\[
\widetilde\Omega_{r,\eta}(\lambda)
=\Delta\widetilde D_{r,\eta}(\lambda),
\]
one has the corrected spectral CF identity
\[
\widetilde\Omega_{r,\eta}(\lambda)\Delta^{-1}
\widetilde\Omega_{r,\eta}(\mu)
=
\widetilde\Omega_{r,\eta}(\mu)\Delta^{-1}
\widetilde\Omega_{r,\eta}(\lambda).
\]
\end{theorem}

\begin{proof}
Write \(q_{ij}=q_i-q_j\), \(v(x)=\theta(x+r\eta)/\theta(x)\), and
suppress the superscripts on \(H_a,V_I\).  In \(H_aH_b\) the pair
\((I,J)\) contributes \(V_I\,\varsigma_I(V_J)\mathsf T_I\mathsf T_J\)
by~\eqref{eq:ore-shift-rule}, where \(\varsigma_I=\prod_{i\in I}\varsigma_i\).
Fix the resulting shift monomial.  Let \(C\) be the set of indices
shifted twice, \(S\) those shifted once, and \(O\) those left fixed.
Then \(I=C\cup A\) and \(J=C\cup(S\setminus A)\).  The coefficient
is a sum over \(A\subseteq S\) of size \(a-|C|\).

For \(c\in C,\ o\in O\), the first factor \(V_I\) contributes
\(v(q_{co})\) and the translated factor contributes \(v(q_{co}+\eta)\).
For \(c\in C,\ s\in S\), one obtains \(v(q_{cs})\) from the first
factor if \(s\notin A\), and from the second if \(s\in A\), since in
that case both arguments have already shifted.  Likewise \(s\in S\)
and \(o\in O\) contribute \(v(q_{so})\) in either case.  Their common
product is
\[
\begin{aligned}
K(C,S,O)={}&
  \prod_{\substack{c\in C\\o\in O}}v(q_{co})v(q_{co}+\eta)\\
&{}\cdot\prod_{\substack{c\in C\\s\in S}}v(q_{cs})
        \prod_{\substack{s\in S\\o\in O}}v(q_{so}).
\end{aligned}
\]
The remaining pairs have \(i\in A,\ j\in S\setminus A\).  Their weight is
\[
w(x)=v(x)v(-x-\eta)
=\frac{\theta(x+r\eta)\theta(x+(1-r)\eta)}
       {\theta(x)\theta(x+\eta)},\qquad x=q_{ij}.
\]
The coefficient of the fixed shift is therefore
\[
K(C,S,O)\!
\sum_{\substack{A\subseteq S\\ |A|=a-|C|}}
\ \prod_{\substack{i\in A\\j\in S\setminus A}} w(q_{ij}).
\]
In \(H_bH_a\) the common product is the same, and the subset size is
\(b-|C|=|S|-(a-|C|)\).  In multiplicative variables \(w=\Psi_{q,t;p}\)
with \(q=e^{2\pi i\eta}\), \(t=e^{2\pi i r\eta}\).
Theorem~\ref{result:01} equates the two complementary sums (the factor
\(t^{(a-|C|)(b-|C|)}\) in its CF normalization is common to both).
This proves equality of every coefficient, including the empty products.
The difference polynomials therefore commute.  Multiplying their
commutation relation on the left by \(\Delta\) gives the stated CF exchange.
\end{proof}

\paragraph{Differential limit.}
Work in formal power series in \(\eta\) with meromorphic differential
operators as coefficients.  Taylor's formula
\(\mathsf T_i=\exp(\eta\partial_i)\) respects the Ore product
rule~\eqref{eq:ore-shift-rule}.  To compute the leading coefficient,
use two independent sets of variables.  Write
\(f(q)=\sum_{i<j}\log\theta(q_i-q_j)\).  For a test function \(F\),
one has
\[
\begin{aligned}
\widetilde D_{r,\eta}(\lambda)F(q)
={}&e^{-f(q)}\left.
\prod_{i=1}^n\left(e^{\eta(r\partial_{x_i}+\partial_{y_i})}-\lambda\right)
\bigl(e^{f(x)}F(y)\bigr)\right|_{x=y=q}.
\end{aligned}
\]
Indeed, selecting a subset \(I\) of exponential factors gives
\(e^{f(q+r\eta\mathbf1_I)-f(q)}F(q+\eta\mathbf1_I)\), whose
coefficient is exactly \(V_I^{(r,\eta)}\).  For
\(\lambda=1-\eta u\), each factor is
\(\eta(u+r\partial_{x_i}+\partial_{y_i})+O(\eta^2)\).
The coefficient of \(\eta^n\) is therefore the subset expansion
with \(\Delta=e^f\); separating \(\partial_i=\partial_Q+\delta_i\)
gives the relative coefficients \(R_k\) already defined.  All terms of
order less than \(n\) vanish before restriction to \(x=y=q\).  Thus
\begin{equation}\label{eq:differential-limit}
\begin{aligned}
B_\eta(u)&:=\eta^{-n}\widetilde D_{r,\eta}(1-\eta u)
             =B_0(u)+O(\eta),\\
B_0(u)&=\sum_{k=0}^nR_k(u+\partial_Q)^{n-k}.
\end{aligned}
\end{equation}

\begin{proof}[Second proof of Theorem~\ref{thm:relative-commutativity}]
By Theorem~\ref{thm:difference-commutativity},
\([B_\eta(u),B_\eta(v)]=0\).  Neither factor has a negative power of
\(\eta\) in~\eqref{eq:differential-limit}, so the constant coefficient
is \([B_0(u),B_0(v)]=0\).  On functions of the relative variables
\(\partial_Q\) vanishes and every \(R_k\) preserves this subspace.  Hence
\[
0=\sum_{j,k=0}^n u^{n-j}v^{n-k}[R_j,R_k].
\]
The coefficient of each monomial vanishes.  Since the \(R_k\) act
only in the relative directions, the same identity holds with \(Q\)
as a parameter on every local test function.  This proof uses the
subset-sum identity and the determinant expansion for \(\Delta=e^f\).
\end{proof}

In the original Frobenius frame, conjugation of \(B_0(u)\) by
\(A(Q)^{-r}(\,\cdot\,)A(Q)^r\) gives \(\widetilde D_n(u)\), since
it sends \(\partial_Q\) to \(\mathcal D_Q=\partial_Q+ra'(Q)\).
At finite step the same conjugation multiplies the coefficient of
\(\mathsf T_I\) by \([A(Q+s)/A(Q)]^r\), where \(s=\eta|I|\).
The raw determinant instead contributes \(A(Q+rs)/A(Q)\).
On a chart with \(a=\log A\), their logarithmic difference is
\[
a(Q+rs)-a(Q)-r\bigl(a(Q+s)-a(Q)\bigr)
=\tfrac12 r(r-1)s^2a''(Q)+O(s^3).
\]
For every \(m\geq2\), the coefficient of \(s^m/m!\) in this difference is
\((r^m-r)a^{(m)}(Q)\), the excess block weight removed in
Theorem~\ref{thm:q-correction}.

\subsection{The coordinate-sum correction for the full DELL current}
\label{sec:dell-current}

We return to the determinant of Grekov and Zotov
\cite[Theorem~2.3 and Eqs.~(2.32)--(2.34)]{GrekovZotov2021}.
We use their uncentered basis, transpose the matrix and absorb
the sign of the spectral variable into \(z\). Write \(\gamma\) for
the displacement of a section and keep \(\eta\) for the operator
step. The specialization above is \(\gamma=r\eta\).

Adjoin the inverse translations to the Ore algebra and take formal
power series in the momentum nome \(\omega\). Put
\[
 V(q)=\prod_{i<j}\theta(q_i-q_j),\qquad \Delta=A(Q)V(q),
 \qquad e(m)=m(m-1)/2.
\]
Consider the particle rows
\[
 M_{ij}(z)=\sum_{m\in\mathbb Z}z^m\omega^{e(m)}
                  s_j(q_i+\gamma m)\mathsf T_i^m,\qquad
 \Omega_a=[z^a]\rdet M(z).
\]
At each order in \(\omega\) the entries are Laurent polynomials
in \(z\), since \(e(m)\) is nonnegative and tends to infinity at
both ends. Entries in different rows commute. For
\(m\in\mathbb Z^n\) write \(|m|=\sum_i m_i\),
\(E(m)=\sum_i e(m_i)\) and
\(\mathsf T^m=\prod_i\mathsf T_i^{m_i}\). In the odd theta convention put
\[
 D_a=\sum_{|m|=a}\omega^{E(m)}
        \frac{V(q+\gamma m)}{V(q)}\mathsf T^m,\qquad
 c_a(Q)=\frac{A(Q+\gamma a)}{A(Q)}.
\]

\begin{proposition}[Correction of the left ratios]\label{prop:dell-correction}
For each \(a\in\mathbb Z\) one has
\begin{equation}\label{eq:dell-left}
 \Delta^{-1}\Omega_a=c_a(Q)D_a,\qquad
 H_a:=D_0^{-1}D_a=c_a(Q)^{-1}\Omega_0^{-1}\Omega_a .
\end{equation}
At \(\omega=0\) and \(\gamma=r\eta\) these \(H_a\), for
\(0\leq a\leq n\), are \(H_a^{(r,\eta)}\) of Theorem~\ref{result:19}.
\end{proposition}

\begin{proof}
Choose the summand \(m_i\) in row \(i\). Its shift passes through
the entries of all other rows, so the resulting scalar determinant is
\[
 \det\bigl(s_j(q_i+\gamma m_i)\bigr)
   =A(Q+\gamma|m|)V(q+\gamma m).
\]
This gives the first identity, the mode expansion of the Grekov--Zotov
determinant. The only vector of charge and energy zero is \(m=0\).
Thus \(D_0=1+O(\omega)\) has a two-sided formal inverse and
\(\Omega_0^{-1}=D_0^{-1}\Delta^{-1}\) over meromorphic coefficients.
Every shift of charge zero preserves \(Q\), hence \(D_0^{-1}\)
commutes with \(c_a(Q)\). This proves the second identity with the
indicated order of the factors. At \(\omega=0\) each \(m_i\) is
zero or one, \(D_0=1\), and the quotient of the two Vandermonde
factors is precisely the crossing weight \(V_I^{(r,\eta)}\).
\end{proof}

\paragraph{Normalization and the exchange identity.}
In version~3 of~\cite{KS} the coefficient of \(z^a\) in the raw
current has a sign \((-1)^a\) and a common odd theta Vandermonde
on the left. The latter cancels in the left ratio, giving
\((-1)^a H_a\). For comparison, write Koroteev's current
\cite[Eqs.~(1.15)--(1.17)]{Diamond} as
\(\sum_a(-z)^aD_a^{\rm K}\). Put \(t=e^{2\pi i\gamma}\), using
the additive lift for half-powers. In his normalization the pair
\(i,j\) has the factor \(t^{m_j}\) in front of the multiplicative
theta quotient. In ours it has \(t^{-(m_i-m_j)/2}\).
Their quotient is \(t^{(m_i+m_j)/2}\). Consequently
\[
 D_a^{\rm K}=t^{(n-1)a/2}D_a,\qquad
 (D_0^{\rm K})^{-1}D_a^{\rm K}=t^{(n-1)a/2}H_a .
\]
It follows from Koroteev's theorem~\cite[Theorem~1.17]{Diamond}
that the first \(n-1\) positive modes \(H_a\) commute as formal
series at generic parameters. See also~\cite{VRDELL} for a proof by
theta factorization in the particle variables.

Put \(\bar\Omega_a=c_a(Q)^{-1}\Omega_a\), so
\(\bar\Omega_0=\Omega_0\). By~\eqref{eq:dell-left}, commutativity
is equivalent to
\begin{equation}\label{eq:dell-exchange}
 \bar\Omega_a\Omega_0^{-1}\bar\Omega_b
 =\bar\Omega_b\Omega_0^{-1}\bar\Omega_a,\qquad 1\leq a,b<n .
\end{equation}
This extends the exchange identity of
Theorem~\ref{thm:difference-commutativity} to the indicated modes.
Here the middle inverse is itself a series of difference operators.
The implication uses the DELL commutativity theorem. The determinant
expansion alone gives~\eqref{eq:dell-left}.

\paragraph{Why the correction matters even for separated rows.}
Write \(L_a=\Omega_0^{-1}\Omega_a=c_a(Q)H_a\).
Every shift in \(H_a\) increases \(Q\) by \(\eta a\). Thus, with
\(C_{ab}(Q)=c_a(Q)c_b(Q+\eta a)\), one has identically
\[
 [L_a,L_b]=C_{ab}(Q)[H_a,H_b]
            +(C_{ab}(Q)-C_{ba}(Q))H_bH_a .
\]
Take \(n=3\) and a Frobenius frame in which \(A\) is a translate
of the odd theta function up to a nowhere vanishing factor. Then
\[
 C_{12}-C_{21}=
 \frac{A(Q+\gamma)A(Q+\eta+2\gamma)}{A(Q)A(Q+\eta)}
 -
 \frac{A(Q+2\gamma)A(Q+2\eta+\gamma)}{A(Q)A(Q+2\eta)} .
\]
If \(A(v)=0\), only the first term has a pole at \(Q=v-\eta\)
for generic parameters. Moreover \(H_2H_1\ne0\) already at
order zero, since the shift \((2,1,0)\) comes from the unique
ordered pair of subsets \(\{1,2\},\{1\}\) and has a nonzero
meromorphic coefficient. Thus the uncorrected left ratios fail to
commute although the rows satisfy the CF relations. For
\(\gamma=\eta\) the two fractions agree by cancellation.

\section{The corrected CF family and the question of elliptic minors}
\label{sec:elliptic-minors}

\begin{theorem}[Summary of the corrected CF construction]\label{result:21}
Let the particle-row Ore algebras satisfy Cartier--Foata separation, let the
interpolation determinant have Frobenius form
\[
\Delta=A(Q)\prod_{i<j}\theta(q_i-q_j),
\]
and use the row operators
\(T_s(u)=s(\partial+u)+rs'\).  After replacing the weight \(r^m\) of each contribution
\((\log A)^{(m)}\) from a partition block by \(r\), for \(m\geq2\), the corrected spectral determinant is the matching--Capelli
polynomial
\[
\widetilde D_n(u)=
\sum_{k=0}^nR_k(u+\mathcal D_Q)^{n-k},
\]
and
\[
[R_j,R_k]=0
\qquad (0\leq j,k\leq n).
\]
Theorem~\ref{thm:triple-decomposition} expresses each \([R_2,R_k]\) as
a sum of scalar Fay expressions multiplied by matching operators on
complementary particle indices.  All coefficients in the matching correction
are products of pair terms \(-r(r-1)U_{ij}\).

\end{theorem}

\begin{proof}
Theorems~\ref{thm:matching}, \ref{thm:q-correction}, and
\ref{thm:matching-capelli} identify the corrected determinant with the
displayed relative family.  Theorem~\ref{thm:triple-decomposition} and the
Frobenius--Stickelberger identity prove \([R_2,R_k]=0\).
Theorem~\ref{thm:relative-commutativity} proves the remaining commutators
by the Ochiai--Oshima--Sekiguchi formula.  Independently, the constant
coefficient of the commutator in~\eqref{eq:differential-limit} yields all
the same identities.  The fixed-spectral formulation
and the finite-shift construction are given in
Theorems~\ref{thm:fixed-spectral} and \ref{thm:difference-commutativity}.
\end{proof}

\subsection{Two interpolation matrices for DELL}
\label{sec:dell-surface}

The example at the end of Section~\ref{sec:dell-current} raises a
natural question. Can the corrected left ratios be realized as
ratios of maximal minors of a single rectangular CF matrix, as in
\cite{EnriquezRubtsov2003}? In the classical problem Koroteev's
separated points give precisely such a matrix.

To compare the classical functions, take the commutative symbol
with \(\gamma\) fixed. Thus we specialize the operator step
\(\eta\) to zero in the multiplication law and send
\(\mathsf T_i\) to an independent multiplicative momentum \(P_i\).
This differs from the differential limit above, where \(\gamma=r\eta\)
tends to zero. On the centered chart
\(\sum_i q_i=0,\ \prod_i P_i=1\) we obtain
\[
 O_a=\sum_{|m|=a}\omega^{E(m)}
        \frac{V(q+\gamma m)}{V(q)}\prod_i P_i^{m_i},
 \qquad H_a^{\rm cl}=\frac{O_a}{O_0}.
\]
These are the modes and ratios of~\cite[Section~1.3]{Diamond},
where the displacement denoted by \(\eta\) is our \(\gamma\).
In the intertwiner frame the factor removed from mode \(a\) is
\(\theta(u-a\gamma)/\theta(u)\), with \(u\) the surface spectral
coordinate. This is the specialization at \(Q=0\) of \(c_a(Q)\)
for \(A(Q)\) proportional to \(\theta(u-Q)\). Centering here takes
place after passing to symbols. A single quantum particle shift
does not preserve the hyperplane \(Q=0\).

Put \(d=n-1\). On the regular centered chart of
\cite[Theorem~1.10 and Corollary~1.11]{Diamond}, order the distinct
separated points \(b_1,\ldots,b_d\) on the Abelian surface of that
construction. Let \(F_0,\ldots,F_d\) be the basis of theta sections
of the line bundle of type \((1,n)\) in Eq.~(1.6) of~\cite{Diamond}.
The spectral section vanishes at the \(b_i\). Where \(O_0\ne0\)
this gives
\[
 F_0(b_i)+\sum_{k=1}^d F_k(b_i)H_k^{\rm cl}=0,\qquad
 i=1,\ldots,d.
\]
Let \(B=(F_j(b_i))_{1\le i\le d,\,0\le j\le d}\) in local frames,
and let \(B_{\widehat k}\) denote deletion of column \(k\).
The evaluation map has a one-dimensional kernel on this chart,
so \(B_{\widehat 0}\) is invertible. Hence
\begin{equation}\label{eq:dell-minors}
 \operatorname{symb}\bigl(\Omega_0^{-1}\bar\Omega_k\bigr)
 =\frac{O_k}{O_0}
 =(-1)^k\frac{\det B_{\widehat k}}{\det B_{\widehat 0}} .
\end{equation}
Here we compare classical functions on the common regular chart.
The formal symbol on the left gives the expansion of \(O_k/O_0\)
at \(\omega=0\). A change of local
frame scales a whole row and cancels in the ratio.

This is the Poisson interpolation construction of
\cite[Theorem~2.1]{EnriquezRubtsov2003}. Indeed, write
\(f=F_0+\sum_k H_k^{\rm cl}F_k\) and differentiate the interpolation
equations in the \(i\)-th separated pair alone. With \(d_b f\)
taken at fixed coefficients, one gets
\[
 d_iH_k^{\rm cl}=-(B_{\widehat 0}^{-1})_{ki}\,d_b f(b_i).
\]
The two differentials entering a Poisson bracket are proportional
in each separated plane. Koroteev's construction supplies the
symplectic chart and identifies the interpolated functions with
the particle Hamiltonians.

\begin{problem}[Quantum separation of variables]
Let \(\widehat B\) quantize the evaluations in \(B\), with each
row acting in its own separated pair, and put
\(\widehat\Delta_k=\rdet\widehat B_{\widehat k}\).
Can one choose these operators and an invertible change of
representation \(\mathcal U\) so that, after fixing the central
total shift, one has simultaneously
\[
 \mathcal U^{-1}
 \bigl((-1)^k\widehat\Delta_0^{-1}\widehat\Delta_k\bigr)\mathcal U
       =\Omega_0^{-1}\bar\Omega_k,\qquad 1\le k\le d\,?
\]
Here \(\mathsf T_1\cdots\mathsf T_n\) is central in the relative
operator algebra, and its centered character is one. The product
\(\Omega_0^{-1}\bar\Omega_k\) is formed before restriction to this
character, since the separate factors can depend on \(Q\). The domains, inverses and
compatibility with changes of frame are part of the question.
\end{problem}

Already for \(n=3\) the two ratios of a \(2\times3\) matrix must
reproduce both corrected modes of the \(3\times3\) determinant
under the same transformation. Under the CF and invertibility
hypotheses of~\cite[Corollary~1.1]{EnriquezRubtsov2003} the
separated ratios commute. This alone does not identify them with
the prescribed operators. Equation~\eqref{eq:dell-minors} gives
the identification at the level of symbols.

A related question concerns the proof of~\eqref{eq:dell-exchange}
in particle coordinates. In the differential problem
Theorem~\ref{thm:triple-decomposition} and
Appendix~\ref{sec:koszul} exhibit the commutators with \(R_2\)
as sums of three-particle Fay expressions with explicit operator
coefficients. It would be interesting to find an analogous
decomposition for the difference of the two sides
of~\eqref{eq:dell-exchange}, including the intermediate inverse.

\paragraph{Exchange of different rows.}
What changes if different particle rows obey an exchange law?  In our
determinants, two factors from different rows can pass through one another.
Even in the difference proof the translations act on particle coordinates,
and the identity for the crossing weights is scalar.  Neither proof
requires a dynamical Fay identity.  Such an identity would have a
different task in a theory of dynamical elliptic minors.  Exchanging
two entries can then shift an auxiliary parameter, and the shifted
argument must be tracked through the next exchange.

One can ask for elliptic minors whose Cramer, Pl\"ucker, and Sylvester
identities respect these shifts.  The associative Yang--Baxter equation
and its opposite are candidates for the two orders of
antisymmetrization.  Depending on the symmetries of the chosen kernel,
the opposite orientation may follow from the first.  The resulting
calculus would have to recover the theta-Cramer formulas proved here
on separated rows and give the \(q\)-Manin and ordinary Manin identities
in the corresponding degenerations. The particle rows of
Section~\ref{sec:dell-current} already accommodate elliptic dependence
on momentum. It remains to construct the quantum change of variables
to the surface rows and to determine which exchange relations it
preserves.

\Needspace{9\baselineskip}
\subsection*{Acknowledgements}

This paper grew out of V.R.'s long collaboration with B.~Enriquez, to whom
we owe our first and deepest thanks. Over the years we have discussed this
subject in various contexts with H.~Braden, P.~Cartier, A.~Gorsky,
A.~Marshakov, A.~Mironov, A.~Morozov, N.~Nekrasov, A.~Odesskii,
M.~Olshanetsky and S.~Ruijsenaars. We apologize to anyone whose name we
may have omitted.

V.R. thanks P.~Koroteev for drawing his attention to the relation
between Corollary~1.11 of~\cite{Diamond} and the interpolation
construction of~\cite{EnriquezRubtsov2003}.

We are grateful to A.~Zotov for interesting and fruitful discussions
and for sending us his manuscript~\cite{Z}. V.R. also thanks
V.~Buchstaber and M.~Kornev for many helpful conversations about the
commutator identities in Section~\ref{sec:commutator-triples}.

Our discussions with A.~Grekov and E.~Zenkevich at the Euler International
Mathematical Institute in the summer of 2019 were crucial to our
understanding of why the uncorrected spectral commutation relation fails
in general. The obstruction comes from the factor \(A(Q)\) in the
interpolation determinant, where \(Q\) is the sum of the particle
coordinates.

\subsection*{Declaration of generative AI and AI-assisted technologies in the manuscript preparation process}

The main concepts and ideas of this work predate the availability of
generative AI tools of this kind. We used ChatGPT (versions 6.1 and 6.2)
for a preliminary review of the mathematical arguments, for help editing
the exposition and in preparing the comparison with the DELL constructions
in Sections~\ref{sec:ore-difference} and~\ref{sec:elliptic-minors}. We reviewed and edited the earlier manuscript, making minor mathematical
corrections and correcting typographical errors. We take full responsibility for the mathematical arguments,
the exposition and the references.

\appendix
\section[A Koszul formulation of the Fay commutator identities]{A Koszul formulation of the\\Fay commutator identities}\label{sec:koszul}

Before the elliptic potential is substituted, the commutator in
Theorem~\ref{thm:triple-decomposition} need not vanish.  Its expansion
places a Fay polynomial on the left of each remaining differential
operator.  This order of the two factors puts the formal commutator
in the right ideal generated by the Fay polynomials.  We give the
degree-one chain whose boundary realizes this identity.

First replace the functions \(U_{ij}\) and their derivatives by independent
symbols.  A \emph{formal jet} \(U_{ij}^{(m)}\) represents the \(m\)-th
derivative of a one-variable pair potential, without imposing an equation
on that potential.  Let
\[
\mathcal A_{\mathrm{jet}}
=\C[U_{ij}^{(m)}:1\leq i<j\leq n,\ m\geq0],
\qquad
U_{ij}^{(0)}=U_{ij},\quad U_{ij}^{(1)}=V_{ij}.
\]
Extend the symbols to reversed indices by
\[
U_{ji}^{(m)}=(-1)^mU_{ij}^{(m)}.
\]
The commuting derivations \(\delta_a\) are specified on generators by
\[
\delta_a(U_{ij}^{(m)})
=(\delta_{ai}-\delta_{aj})U_{ij}^{(m+1)},
\qquad \sum_{a=1}^n\delta_a=0,
\]
where \(\delta_{ai}\) is the Kronecker delta.  The derivations extend to
all polynomials by linearity and the product rule.

Let \(\mathcal D_{\mathrm{jet}}\) be the algebra of differential operators
generated by \(\mathcal A_{\mathrm{jet}}\) and these commuting derivations,
subject to \(\sum_a\delta_a=0\) and the product rule
\[
\delta_a h=h\delta_a+\delta_a(h),
\qquad h\in\mathcal A_{\mathrm{jet}}.
\]
This is the formal relative version of the differential Ore algebra
in Section~\ref{sec:ore}, with coefficients in \(\mathcal A_{\mathrm{jet}}\).
Equivalently,
\[
\mathcal D_{\mathrm{jet}}
=\mathcal A_{\mathrm{jet}}\rtimes
\C[\delta_1,\ldots,\delta_n]/(\textstyle\sum_a\delta_a).
\]
Here \(\rtimes\) specifies that coefficients and derivative symbols
are multiplied using the displayed Ore relations.  The relation
\(\sum_a\delta_a=0\) is consistent because this sum annihilates every
coefficient generator.  Eliminating
\(\delta_n=-\sum_{a<n}\delta_a\) leaves \(n-1\) independent
commuting derivative symbols.  Every operator has the unique finite
normal form
\[
\sum_{\nu\in\mathbb Z_{\geq0}^{n-1}}
h_\nu\delta_1^{\nu_1}\cdots\delta_{n-1}^{\nu_{n-1}},
\qquad h_\nu\in\mathcal A_{\mathrm{jet}}.
\]

For \(A\subseteq N\), define the formal matching operators by
\[
\widehat{\mathcal R}_s^{(A)}
=\sum_{\substack{M\text{ a matching in }A\\2|M|\leq s}}
(-g)^{|M|}U_M\,
e_{s-2|M|}\bigl((\delta_i)_{i\in A\setminus V(M)}\bigr),
\qquad g=r(r-1),
\]
with \(\widehat{\mathcal R}_0^{(A)}=1\), and put
\(\widehat R_k=\widehat{\mathcal R}_k^{(N)}\).
Here the derivatives are those for the original set \(N\); restricting
the matching to \(A\) does not redefine the relative derivatives.
These expressions belong to \(\mathcal D_{\mathrm{jet}}\).
They are the formal counterparts of the conjugated operators
\(e^{rf}R_ke^{-rf}\), rather than of the operators \(R_k\) themselves.

For each triple \(\alpha=(i,j,\ell)\) with \(i<j<\ell\), put
\[
F_{ij\ell}
=V_{ij}(U_{i\ell}-U_{j\ell})
+V_{j\ell}(U_{ij}-U_{i\ell})
+V_{i\ell}(U_{ij}-U_{j\ell}).
\]
Let \(\mathcal T_n\) be the set of these triples and let \(E_n\) be the
complex vector space with basis
\((\varepsilon_\alpha)_{\alpha\in\mathcal T_n}\).
The \emph{Koszul complex} associated with these commuting coefficients has
chain modules
\[
K_p=\bigwedge^p E_n\otimes_{\C}\mathcal D_{\mathrm{jet}},
\qquad p\geq0,
\]
where the exterior product records an alternating list of \(p\) triples.
The differential \(d_p:K_p\to K_{p-1}\) is
\[
\begin{aligned}
d_p(&\varepsilon_{\alpha_1}\wedge\cdots\wedge
\varepsilon_{\alpha_p}\otimes P)\\
&=\sum_{a=1}^p(-1)^{a-1}
\varepsilon_{\alpha_1}\wedge\cdots\widehat{\varepsilon_{\alpha_a}}
\cdots\wedge\varepsilon_{\alpha_p}\otimes F_{\alpha_a}P.
\end{aligned}
\]
The hat over an exterior factor means that it is omitted.
The coefficients \(F_\alpha\) commute with one another, so successive
differentials satisfy \(d_{p-1}d_p=0\).

Identify \(K_0\) with \(\mathcal D_{\mathrm{jet}}\).  Then
\[
\operatorname{im}d_1
=\sum_{\alpha\in\mathcal T_n}F_\alpha\mathcal D_{\mathrm{jet}}
=I_{\rm Fay}\mathcal D_{\mathrm{jet}},
\qquad
I_{\rm Fay}=(F_\alpha:\alpha\in\mathcal T_n)
\subseteq\mathcal A_{\mathrm{jet}}.
\]
This is the \emph{right ideal} generated by the Fay polynomials: its
elements are finite sums \(\sum_\alpha F_\alpha P_\alpha\), and it is
closed under multiplication by an arbitrary differential operator on the
right.  Thus an operator is in this ideal exactly when it is a boundary
in degree zero, meaning the image under \(d_1\) of a degree-one chain.

\begin{theorem}[Commutators as boundaries in degree zero]\label{result:11}
For \(3\leq k\leq n\), the degree-one chain
\[
\widehat\Xi_{2k}
=g^2\sum_{i<j<\ell}
\varepsilon_{ij\ell}\otimes
\widehat{\mathcal R}_{k-3}^{(N\setminus\{i,j,\ell\})}
\]
satisfies
\[
d_1\widehat\Xi_{2k}=[\widehat R_2,\widehat R_k].
\]
Consequently, a specialization preserving the derivations and sending
every \(F_{ij\ell}\) to zero sends each of these commutators to zero.
\end{theorem}

\begin{proof}
The matching calculation in the proof of
Theorem~\ref{thm:triple-decomposition}, after replacing the covariant
derivatives \(L_i\) by \(\delta_i\), uses only
the product rule and the derivative rules for the pair potentials.
It therefore gives the formal identity
\[
[\widehat R_2,\widehat R_k]
=g^2\sum_{i<j<\ell}
F_{ij\ell}\,
\widehat{\mathcal R}_{k-3}^{(N\setminus\{i,j,\ell\})}.
\]
The right-hand side is \(d_1\widehat\Xi_{2k}\) by definition.
Every term vanishes under the stated specialization.
\end{proof}

For the theta specialization, send
\[
U_{ij}^{(m)}\longmapsto b^{(m+2)}(q_i-q_j),
\qquad b=\log\theta.
\]
The Fay polynomials become the vanishing three-point
Frobenius--Stickelberger determinants.  On a theta chart where a branch of
\(f=\sum_{i<j}\log\theta(q_i-q_j)\) is chosen, multiplication by
\(e^{rf}\) conjugates \(L_i\) to \(\delta_i\).  Hence the specialized
formal operators satisfy
\[
\widehat R_k=e^{rf}R_ke^{-rf},
\qquad
[R_2,R_k]=e^{-rf}[\widehat R_2,\widehat R_k]e^{rf}=0.
\]
This recovers the commutators with \(R_2\) in the original theta
trivialization.  The argument makes no assertion about exactness of the
Koszul complex in higher degrees.

\bigskip
\noindent\textit{Ilia Gaiur}\\
Institut des Hautes \'Etudes Scientifiques (IHES)

\bigskip
\noindent\textit{Vladimir Roubtsov}\\
LAREMA, UMR 6093 du CNRS\\
University of Angers\\
Email: \texttt{volodya@univ-angers.fr}

\end{document}